\pdfoutput=1
\documentclass[11pt,a4paper]{article}
\usepackage[T1]{fontenc}
\usepackage[utf8]{inputenc}
\usepackage{lmodern}
\usepackage{textcomp}
\usepackage[margin=2.5cm]{geometry}
\usepackage{amsmath,amssymb}
\usepackage[dvipsnames]{xcolor}
\usepackage{graphicx}
\usepackage{longtable,booktabs,array,calc}
\usepackage{float}
\usepackage[font=small,labelfont=bf,labelsep=colon]{caption}
\usepackage[authoryear,round]{natbib}
\setcitestyle{aysep={}}
\usepackage{authblk}

\usepackage{setspace}
\usepackage{microtype}
\usepackage[hyphens]{url}
\usepackage[colorlinks=true,linkcolor=MidnightBlue,citecolor=MidnightBlue,urlcolor=MidnightBlue]{hyperref}

\title{No shelter for small trees in dense stands in warmer and drier climates: evidence from unmanaged European forest reserves}
\author[1]{Yannek Käber}
\author[2]{Jeanne Portier}
\author[3]{Christof Bigler}
\author[3]{Harald Bugmann}
\author[4]{Markus Blaschke}
\author[5]{Kris Vandekerkhove}
\author[6]{Kamil Král}
\author[2]{Jokin Idoate-Lacasia}
\author[7,8]{Nadja Rüger}
\author[9]{Yoan Paillet}
\author[6,10]{Pavel Šamonil}
\author[11]{Thomas A. Nagel}
\author[12]{Tuomas Aakala}
\author[2]{Martina Hobi}
\author[13]{Stanislav Kucbel}
\author[14]{Marco Carrer}
\author[15]{Bogdan Brzeziecki}
\author[6]{David Janík}
\author[16]{Myroslav Kabal}
\author[17]{Peter Meyer}
\author[18]{Renzo Motta}
\author[19]{Lucia Seebach}
\author[20]{Miroslav Svoboda}
\author[21]{Jerzy Szwagrzyk}
\author[20]{Ondrej Vostarek}
\author[22]{Tzvetan Zlatanov}
\author[2]{Jonas Stillhard}
\affil[1]{Biometry and Environmental System Analysis, University of Freiburg, Germany}
\affil[2]{Swiss Federal Institute for Forest, Snow and Landscape Research WSL, Switzerland}
\affil[3]{Forest Ecology, Department of Environmental Systems Science, ETH Zürich, Switzerland}
\affil[4]{Bavarian State Institute for Forestry, Germany}
\affil[5]{Research Institute for Nature and Forest (INBO), Belgium}
\affil[6]{Department of Forest Ecology, Landscape Research Institute, Czech Republic}
\affil[7]{German Centre for Integrative Biodiversity Research (iDiv) Halle-Jena-Leipzig, Leipzig, Germany}
\affil[8]{Leipzig University, Faculty of Economics, Leipzig, Germany}
\affil[9]{Univ. Grenoble Alpes, INRAE, LESSEM, France}
\affil[10]{Mendel University in Brno, Czech Republic}
\affil[11]{University of Ljubljana, Slovenia}
\affil[12]{University of Eastern Finland, Finland}
\affil[13]{Technical University in Zvolen, Slovakia}
\affil[14]{Department of Land, Environment, Agriculture and Forestry, University of Padova, Italy}
\affil[15]{Department of Silviculture and Forest Protection, Warsaw University of Life Sciences, Poland}
\affil[16]{Carpathian Biosphere Reserve, Rakhiv, Ukraine}
\affil[17]{Northwest German Forest Research Institute, Germany}
\affil[18]{University of Torino, Italy}
\affil[19]{Forest Research Institute of Baden-Württemberg, Germany}
\affil[20]{Czech University of Life Sciences Prague, Czech Republic}
\affil[21]{University of Agriculture in Krakow, Poland}
\affil[22]{Institute of Biodiversity and Ecosystem Research, Bulgarian Academy of Sciences, Bulgaria}
\date{}

\begin{document}
\maketitle

Correspondence: Yannek Käber, Biometry and Environmental System Analysis, University of Freiburg, Tennenbacher Str. 4, 79106 Freiburg, Germany; phone +49 761 203 8670; yannek.kaeber@biom.uni-freiburg.de

\textbf{Running title:} Natural mortality, density and climate


\section{Abstract}\label{abstract}

Large-scale studies show that tree mortality depends on competition and climate, but it remains unresolved how the competition effect changes from favourable to more stressful climates, and whether small and large trees are affected differently. The stress-gradient hypothesis predicts a weaker competition effect on mortality under climatic stress, whereas studies of drought events found large trees most at risk. We tested these expectations using data from 713,140 tree observations comprising 127,070 deaths across 21 tree species, recorded between 1936 and 2025 in 301 strict forest reserves across Europe. For each species, we modelled the annual mortality hazard as a function of the tree diameter, the basal area of neighbouring trees, the degree-day sum and precipitation. We compared small (10 cm) and large trees (20 to 50 cm, depending on the species) between the central climate sampled for each species and its warm and dry, cold and wet, and warm and wet conditions. Mortality was higher in dense stands across all conditions. Under warm and dry conditions, the hazard ratio of small trees between dense and open stands was about 1.4 times as large as in the central climate. The survival advantage of large trees over small trees was also larger, with a hazard ratio about 1.6 times as large, but was smaller under cold and wet conditions. Both results under warm and dry conditions are opposite to the expectations. Under warm and wet conditions, the change for small trees was similar but uncertain, so heat and water shortage cannot be separated. If the spatial contrast holds over time, small trees in dense stands are unlikely to find shelter as European forests become warmer and drier. Forest models that keep density-dependent mortality constant across climates and tree sizes may therefore underestimate the mortality of small trees in warm and dry regions.

\section{Introduction}\label{introduction}

Tree mortality affects forest structure, species composition and carbon storage, and constitutes a key demographic process in the reorganisation of forests under climate change (\citealp{seidl2017}; \citealp{mcdowell2020}; \citealp{esquivelmuelbert2026}). European temperate forests, which are mostly managed, have experienced a steady increase in tree mortality (\citealp{senf2018}) caused by natural disturbances (\citealp{patacca2023}) and drought (\citealp{senf2020}; \citealp{neumann2017}; \citealp{taccoen2019}). In unmanaged forests, background mortality did not increase consistently over the last century, although it increased in some forest types such as spruce forests (\citealp{woods2021}; \citealp{idoatelacasia2025}). Single-tree mortality is the main contributor to the global biomass turnover (\citealp{vanmantgem2009}; \citealp{das2016}), whereas stand-replacing disturbances account for only about an eighth of the global biomass turnover (\citealp{pugh2019}; \citealp{espiritosanto2014}). This highlights the need to understand mortality as part of forest demographic dynamics. Demographic processes are connected via positive (facilitation) and negative (competition) interactions. Competition is a key factor in tree mortality (\citealp{idoatelacasia2025}) and explained more variation in mortality across 48,088 European inventory plots than tree size or climate (\citealp{kulha2023}).

\begin{figure}[tbp]
\centering
\includegraphics[width=\linewidth]{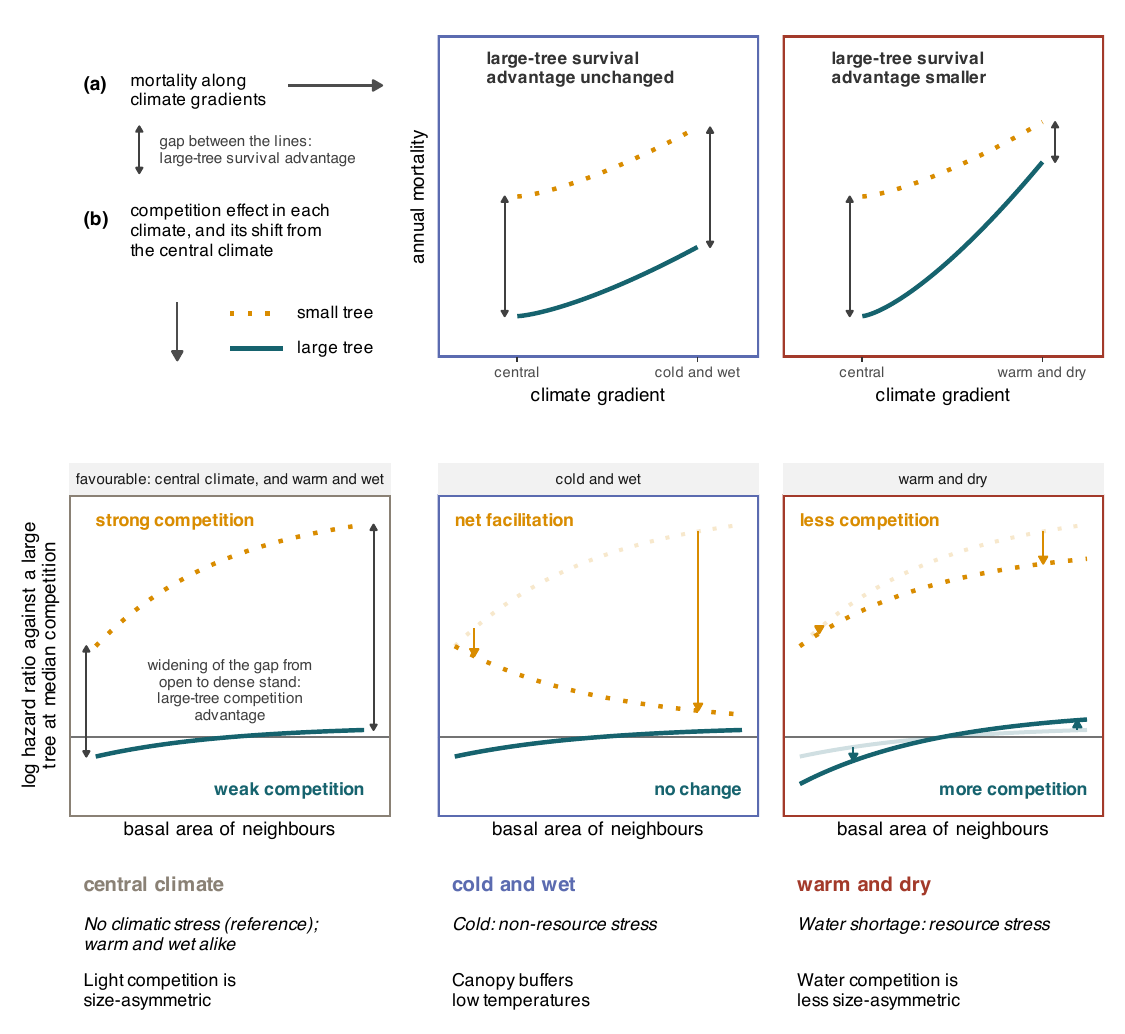}
\caption[]{Conceptual stylized predictions of the stress-gradient hypothesis, extended by stress type and tree size, for a small (dotted) and a large (solid) tree. The central climate is the middle of a species\textquotesingle{} sampled climate, where degree-day sum and precipitation both lie in their middle third. Warm and wet conditions are expected to behave like the central climate, because warmth without water shortage is hardly a stress; we analyse them separately as the warmer of the two favourable climates. (a) Annual mortality at the median competition for each species, from the central climate to cold and wet conditions, and to warm and dry conditions. The gap between the two lines is the large-tree survival advantage. (b) Competition effect in each climatic condition, as measured by the log hazard ratio against a large tree at median competition, along the basal area of neighbours. An increasing line means higher mortality in denser stands, a decreasing line lower mortality. In the central climate, the gap between the two lines widens from the open to the dense stand; this widening is the large-tree competition advantage. Pale lines show the central climate as reference, and arrows indicate the shifts of the line under the climatic condition of each panel. The small-tree line starts above zero in (b) because the hazard decreases with tree size.}
\label{fig:1}
\end{figure}

Neighbouring trees can also increase the mortality of a tree by shading it and by competing with it for soil resources. At the same time, large trees buffer temperature extremes by several degrees, lower vapour pressure deficit and reduce radiation, thus facilitating the survival of dominated neighbours (\citealp{defrenne2019,defrenne2021}; \citealp{zellweger2020}). The stress-gradient hypothesis (SGH) formalises this balance and predicts that facilitation becomes more important as abiotic stress increases (\citealp{bertness1994x}; \citealp{callaway2002}) and competition is more intense under favourable climatic conditions. These simplified predictions have been recognised to depend on the type of stress, on ontogeny, and on the life history strategy of the interacting species (\citealp{maestre2009}; \citealp{michalet2014}; \citealp{holmgren2010x}; \citealp{miriti2006}; \citealp{madrigalgonzlez2016}; \citealp{kaber2023}; \hyperref[fig:1]{Figure 1}).

Based on the SGH and its extensions, we derive expectations for how the competition effect on mortality changes along climatic gradients, and compare the observed mortality patterns with them. Expected changes along climatic gradients follow from the interactions of competition, climatic conditions and tree size (\hyperref[fig:1]{Figure 1}). A general pattern is that large trees die less often than small trees in every climate. The magnitude of these differences, which we define as the large-tree survival advantage, is expected to change along climatic gradients (\hyperref[fig:1]{Figure 1a}). Differences between small and large trees may also partly reflect ontogenetic effects (\citealp{mencuccini2005}). However, identifying ontogenetic patterns in the absence of exact age information is limited because large and small trees can be the same age under vastly different climatic or competitive conditions.

Under warm and dry conditions, competition for water is less size-asymmetric than competition for light, so large trees also compete for water. During drought events, large trees die more often than small trees, because they face a higher hydraulic risk (\citealp{bennett2015}; \citealp{stovall2019}). We assume that this also lowers the survival advantage of large trees in climates that are dry in the long term, although these studies concern single drought events. Small trees, in contrast, should profit from the shade and the cooler microclimate below the canopy, as the stress-gradient hypothesis expects (\citealp{defrenne2019}; \citealp{davis2019}). Under warm and wet conditions, warmth cannot be considered a stress within the sampled climatic range. Nevertheless, the canopy can lower high temperatures through transpirational cooling, as long as the trees have enough soil water (\citealp{drake2018}; \citealp{teskey2015}; \citealp{davis2019}). Small trees benefit from this buffering only if they persist in shade, so their response should depend on the shade tolerance of the species (\citealp{niinemets2006x}; \citealp{kulha2023}). Comparing the two warm conditions thus separates the effect of heat from that of water shortage. If the change were due to heat alone, large trees would respond alike under both conditions. Instead, we expect more competition for large trees only under warm and dry conditions.

Studies of the SGH on adult trees are rare, and the large-scale analyses show idiosyncratic results. Competition was found to be a stronger predictor of background mortality than size or climate, and competition-induced mortality was higher under drought (\citealp{kulha2023}), whereas an analysis of light competition across nine countries found that the effect of light competition on growth and survival weakens towards the dry and cold ends of species' climatic niches (\citealp{beauchamp2025}). In North America, drought-induced mortality in ponderosa pine was higher at higher basal area (\citealp{bradford2022}), while trees overtopped by taller neighbours died less frequently in California\textquotesingle s forests during the 2012--2016 drought (\citealp{ma2023}). Because competition for water and buffering of the microclimate operate simultaneously and in opposite directions, these results are not incompatible, but they have not been reconciled with observational data of natural forest dynamics in Europe.

Almost all continental analyses rely on national forest inventories (e.g. \citealp{kunstler2021}), which pool plots from very different management histories, ranging from regular harvesting to no intervention for decades (\citealp{portier2021}). In managed plots, stand density reflects silvicultural actions such as thinning and harvesting, which are themselves correlated with site quality, species and climate, and dead trees are often salvaged before they can be recorded. In unmanaged beech stands in Germany, almost all drought-induced mortality occurred in small suppressed trees, whereas in managed stands mortality occurred more often in large canopy trees (\citealp{meyer2022}). Unmanaged forests at the European scale are rare (e.g. \citealp{sabatini2018}; \citealp{sabatini2021}), which has limited research on natural dynamics to a few sites and left little opportunity for large-scale analyses along climatic gradients. Only the European Forest Reserve Initiative (EuFoRIa) network (\citealp{kaber2023}; \citealp{idoatelacasia2025}) has made such data available recently.

Most tests of the SGH pool species and ask whether interactions follow the prediction on average (\citealp{he2013}), although its refinements predict that the response depends on the life history strategy of each species (\citealp{maestre2009}; \citealp{michalet2014}; \citealp{kaber2023}). We therefore estimate the response for each species and ask how far the predictions generalise over species.

We use repeated inventories of unmanaged forests from the EuFoRIa network to ask how tree mortality changes with competition along climatic gradients. The EuFoRIa data record mortality in the absence of management. They therefore provide an empirical reference for density-dependent mortality under natural conditions, a key process of forest dynamics under climate change. Unlike earlier continental analyses of mortality (\citealp{kulha2023}; \citealp{beauchamp2025}), these data concern only unmanaged stands. In the same reserves, \citet{kaber2023} found that positive interactions among young trees were rare and that neighbours were more protective under cold than under dry conditions, where young trees competed with their neighbours for water. Whether this also holds for the mortality of established trees of different sizes has not been investigated. \citet{idoatelacasia2025} used the data to show how background mortality changed over the last century. Here we ask how the competition effect differs between climates, and how it differs between small and large trees. We quantify competition by the basal area of all other trees in the plot and allow its effect to depend on climate and tree diameter. Following the stress-gradient hypothesis, we expect a smaller competition effect on small trees under cold and wet and under warm and dry conditions than in the central climate, and little change under warm and wet conditions. Following studies of drought events, we expect a smaller survival advantage of large trees under warm and dry conditions (\hyperref[fig:1]{Figure 1}). Because these climates differ between places, the comparisons indicate how density-dependent mortality may change as forests become warmer and drier, if the spatial patterns hold over time. We address three questions:

\begin{enumerate}
\def\labelenumi{\arabic{enumi}.}
\item
  Is mortality higher in denser stands and for small trees in every climate?
\item
  Does the competition effect change from the central climate to cold and wet, warm and dry, and warm and wet conditions as expected from the extended SGH for small and large trees (\hyperref[fig:1]{Figure 1})?
\item
  To what extent do the predictions generalise over species?
\end{enumerate}

\section{Materials and methods}\label{materials-and-methods}

\subsection{Data}\label{data}

\subsubsection{Forest reserve data}\label{forest-reserve-data}

\begin{figure}[tbp]
\centering
\includegraphics[width=\linewidth]{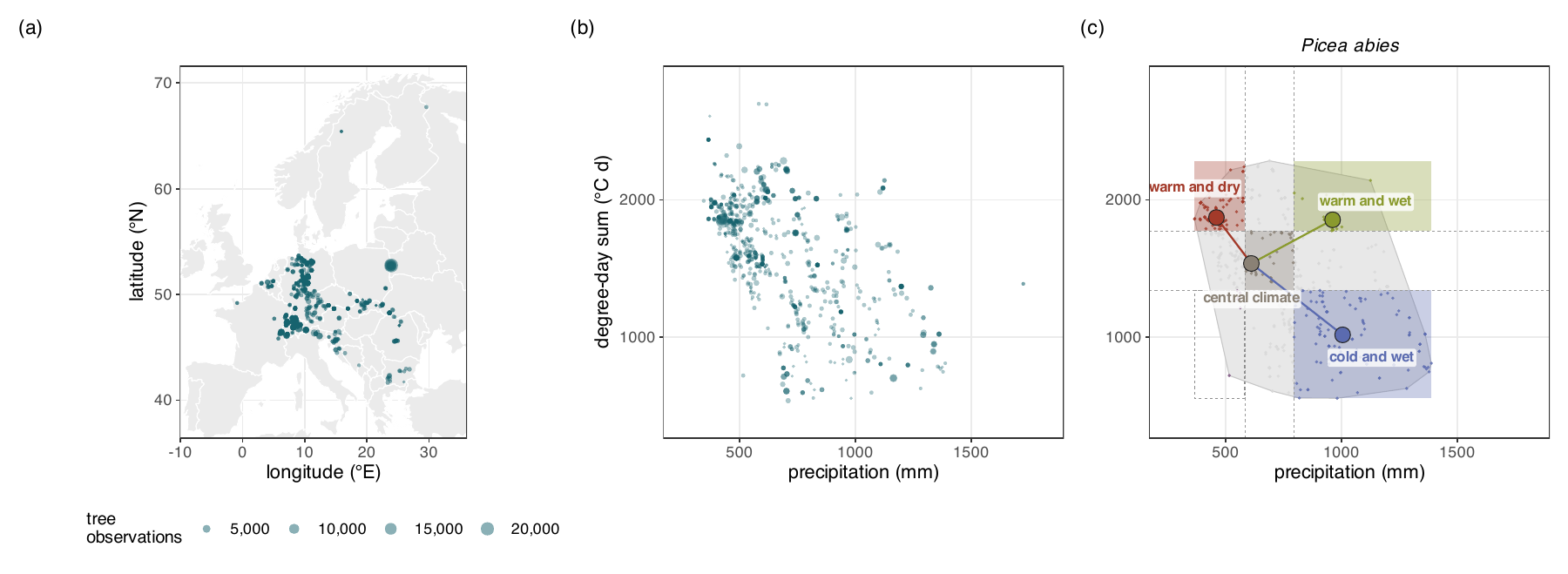}
\caption[]{(a) Inventory plots of the analysed forest reserves; symbol size is the number of tree observations. (b) The plots in climate space. (c) The climatic positions and the stress gradients, with Picea abies as the example: the grey area is the species' climate envelope, the dashed lines cut each climate variable into thirds over its plots, and the four evaluated climatic positions are shaded in their colour; the cold and dry box is outlined only, because it is not evaluated (Methods). The circled points are the median climate of the plots in each climatic position, where the effects are evaluated, and the arrows are the gradients from the central climate to the others. Because the climatic positions are terciles within each species' envelope, the same climate belongs to different climatic positions in different species (\hyperref[fig:S3]{Figure S3}). Map lines delineate study areas and do not necessarily depict accepted national boundaries.}
\label{fig:2}
\end{figure}

Mortality records were derived from 301 strict forest reserves in Europe with 881 inventory plots and repeated full inventories between 1936 and 2025 from the EuFoRIa network (\url{https://euforia-project.org}) (\hyperref[fig:2]{Figure 2}). The 881 plots had a median area of 0.91 ha (range 0.20 to 5.52 ha; \hyperref[fig:S1]{Figure S1}). For this study, we extended the data set described in \citet{kaber2023} with updated inventory records of the Swiss forest reserves up to the year 2025 and with the open inventory of the 27.6 ha plot of Hainich National Park in Germany (\citealp{schorn2026}), inventoried in 2000, 2007, 2014 and 2024. The Hainich plot entered as one reserve, with its 50 m \ensuremath{\times} 50 m subplots pooled into 13 plots of 0.85 to 2.54 ha, as for the other mapped plots in the network.

We defined a tree as dead according to the death coding of each inventory. In most reserves, dead trees were recorded directly. In others, death was inferred when a tree alive at one inventory was not recorded at the next. These definitions were validated and checked for plausibility for each data set (\citealp{kaber2023}; \hyperref[tab:S1]{Table S1}). Diameter at breast height (dbh) inclusion thresholds were reserve specific and ranged from 0 to 10 cm, whereas stand basal area included all recorded trees of at least 7 cm. Because dbh is a predictor in every model and small trees of 10 cm were recorded in every reserve, the different thresholds did not bias the comparison of tree sizes. Stand basal area, in contrast, had to be comparable across reserves and was therefore computed from 7 cm threshold everywhere. In the 69 reserves with a threshold above 7 cm, trees of 7 to 10 cm were missing from it. Where such trees were recorded, they held a median of 0.9\% of stand basal area (95th percentile 6.7\%). The 21 analysed species (below) contributed 713,140 tree observations (one tree recorded in two successive inventories) with 127,070 deaths (\hyperref[fig:S2]{Figure S2}).

Of the 105 tree taxa inventoried, we selected the 21 with the most tree observations for model parameter estimation. The smallest sample among them included 3,780 tree observations in 63 reserves (\hyperref[fig:S2]{Figure S2}). Figures \hyperref[fig:3]{3} and \hyperref[fig:4]{4} show all 21 taxa. Figures \hyperref[fig:5]{5} and \hyperref[fig:6]{6} show the curves of five taxa with many observations and contrasting shade tolerance (\emph{Abies alba}, \emph{Betula} spp., \emph{Fagus sylvatica}, \emph{Picea abies} and \emph{Pinus sylvestris}), and the Supporting Information shows them for all taxa. The figures of the Supporting Information list first the 11 taxa with the most tree observations (\emph{Pinus mugo} replaced with \emph{Alnus glutinosa}, because its 34,909 tree observations came from only 7 reserves). \emph{Quercus robur} and \emph{Q. petraea} were pooled as \emph{Quercus} spp. and \emph{Betula pendula} and \emph{B. pubescens} as \emph{Betula} spp., as in \citet{kaber2023}, because several inventories recorded them only at the genus level. \emph{Salix} spp. pools the willows, which the inventories mostly recorded at the genus level.

\subsubsection{Climate variables}\label{climate-variables}

We extracted climate variables for each plot: the degree-day sum above 5.5 \textdegree{}C (DDS, in \textdegree{}C d) and precipitation (PREC, in mm), both within the growing season April to October. Values are long-term means of the period 1980 to 2018 and were derived from the monthly temperature and precipitation of CHELSA V2.1 (\citealp{karger2017}). If a plot within a reserve consisted of multiple subplots, the value was averaged over these subplots (see also \citet{kaber2023}). The two variables were negatively correlated within 19 of the 21 species (r = \ensuremath{-}0.77 to 0.28 over the plots where a species occurred; the exceptions were \emph{Pinus cembra} and \emph{Pinus mugo}), i.e. the species' ranges mostly run from cold and wet conditions to warm and dry conditions (\hyperref[fig:S3]{Figure S3}).

Climate variables were treated as continuous variables in the models and throughout the analysis, but were categorised for the presentation of the results and effect sizes, so that effect sizes and their changes across climates could be interpreted. The climatic positions were defined as the cells formed by the terciles of both variables over the plots where a species occurred: central, cold and wet, warm and dry (the two ends of the main gradient), and the off-diagonal climatic positions warm and wet, and cold and dry (\hyperref[fig:2]{Figure 2c}; \hyperref[fig:S3]{Figure S3}). The central climate of a species comprised the plots where both degree-day sum and precipitation lay in the middle third of their values over all plots where the species was observed within the data set. However, we did not test whether it is a climatic optimum. Likewise, we did not test whether the cold and wet, and the warm and dry positions are stressful; mortality at median competition was not consistently higher there than in the central climate (\hyperref[fig:S5]{Figure S5}). Each climatic position was evaluated at the median of both climate variables over its plots. The cold and dry corner was not evaluated because it contained too little data (\hyperref[fig:S3]{Figure S3}). Together with the central climate, warm and wet conditions form favourable climates, because warmth without water shortage is hardly a stress within the sampled climate (\hyperref[fig:1]{Figure 1}). We analysed warm and wet conditions separately as the warmer of the two favourable climates, which matters under climate change, although their data coverage is scarce (\hyperref[fig:S3]{Figure S3}).

\subsubsection{Tree size}\label{tree-size}

We evaluated the effects for a ``small tree'' of 10 cm dbh and a species-specific ``large tree''. The small tree was fixed at 10 cm because every species reaches this size and every reserve records trees of this size. The large tree threshold was set within each species\textquotesingle{} observed diameters, because species differ substantially in how large they become, so that the models were evaluated within the observed diameters of nearly all species. There is no general diameter that makes a tree large. The threshold ranges from about 20 cm in cold continental forests to more than 100 cm in productive ones (\citealp{lutz2018}; \citealp{vandekerkhove2018}). Following \citet{lutz2018}, the large tree of a species was the largest of 50, 40, 30 or 20 cm at or below the species' 95th percentile of dbh. 20 cm was also selected for \emph{Corylus avellana} and \emph{Sorbus aria}, which had a lower 95th percentile. The resulting diameters are shown in \hyperref[fig:S2]{Figure S2}. The same two diameters were used in every climatic position of a species. The diameter was used as a continuous variable in every model.

\subsubsection{Competition}\label{competition}

Competition is the basal area per hectare of all other trees of at least 7 cm dbh in the plot, that is, the stand basal area minus the focal tree's own basal area. It was taken at the start of each inventory interval. Where plots were recorded as a grid of subplots, the subplots were pooled into one plot (\citealp{kaber2023}). The unit of competition is therefore the whole plot, 0.2 to 5.5 ha (median 0.9 ha). It is neither the subplot nor the neighbourhood of a single tree. Plot area entered the model only through the per-hectare scaling, i.e. the model had no plot-size term. In a model in which the competition effect could vary with plot area, the competition effect evaluated for a plot of 0.25 ha was nearly the same as in the main model (\hyperref[fig:S9]{Figure S9}). We chose basal area instead of the leaf area index used in \citet{kaber2023} because it is calculated directly from the measured diameters, was recorded consistently in every inventory and can be harmonised across them. Throughout the text, stand density, dense stand and open stand refer to this basal area; the number of trees was not used.

\subsection{Analysis}\label{analysis}

\subsubsection{Mortality models}\label{mortality-models}

We modelled mortality (\(y_{ij}\)) for each tree species with a constant annual hazard (the rate at which a living tree dies per year) \(h_{ij}\) of tree \(i\) over inventory interval \(j\) of length \(\Delta_{ij}\) years (set by the inventory dates of the plot). The probability of death within the interval is then

\begin{equation}
p_{ij} = 1 - \exp( - h_{ij}\,\Delta_{ij}),\qquad y_{ij} \sim \mathrm{Bernoulli}(p_{ij}),
\label{eq:1}
\end{equation}

and the complementary log-log link turns the interval length into an offset with

\begin{equation}
\log\{ - \log(1 - p_{ij})\} = \eta_{ij} + \log\Delta_{ij},\qquad\eta_{ij} = \log h_{ij},
\label{eq:2}
\end{equation}

so the linear predictor is the log annual hazard (\citealp{prentice1978x}; \citealp{fortin2008}; \citealp{archambeau2020}; \citealp{kunstler2021}). The model of each species had a random intercept and random slopes of competition, tree size and their interaction per reserve. The random intercept accounts for differences in the level of mortality between reserves, such as those from inventory design, management legacy and site. The random slopes absorb differences between reserves in the effects of competition and tree size, so that these differences are not attributed to climate and its interactions with tree size and competition.

The full model included tree diameter (DBH), stand basal area (BA), degree-day sum (DDS), precipitation (PREC), interactions between some of the predictor variables, and a random intercept and random slopes \(u_{kr}\) of reserve \(r\). The reserves of a species could differ in the linear effect of tree size (DBH), whereas its curvature (DBH\textsuperscript{2}) was the same in all reserves. All predictor variables were standardised over all trees, and this full model was specified as:

\begin{equation}
\begin{aligned}
\eta_{ij} &= \beta_{0} + u_{0r} \\
 & + (\beta_{\mathrm{DBH}} + u_{1r})\,{\mathrm{DBH}}_{ij} + \beta_{\mathrm{DBH}^{2}}\,{\mathrm{DBH}}_{ij}^{2} \\
 & + (\beta_{\mathrm{BA}} + u_{2r})\,{\mathrm{BA}}_{ij} + (\beta_{\mathrm{BA{:}DBH}} + u_{3r})\,{\mathrm{BA}}_{ij}\,{\mathrm{DBH}}_{ij} \\
 & + \beta_{\mathrm{DDS}}\,{\mathrm{DDS}}_{ij} + \beta_{\mathrm{DDS}^{2}}\,{\mathrm{DDS}}_{ij}^{2} \\
 & + \beta_{\mathrm{PREC}}\,{\mathrm{PREC}}_{ij} + \beta_{\mathrm{PREC}^{2}}\,{\mathrm{PREC}}_{ij}^{2} \\
 & + \beta_{\mathrm{DBH{:}DDS}}\,{\mathrm{DBH}}_{ij}\,{\mathrm{DDS}}_{ij} \\
 & + \beta_{\mathrm{DBH{:}PREC}}\,{\mathrm{DBH}}_{ij}\,{\mathrm{PREC}}_{ij} \\
 & + \beta_{\mathrm{BA{:}DDS}}\,{\mathrm{BA}}_{ij}\,{\mathrm{DDS}}_{ij} \\
 & + \beta_{\mathrm{BA{:}PREC}}\,{\mathrm{BA}}_{ij}\,{\mathrm{PREC}}_{ij} \\
 & + \beta_{\mathrm{BA{:}DBH{:}DDS}}\,{\mathrm{BA}}_{ij}\,{\mathrm{DBH}}_{ij}\,{\mathrm{DDS}}_{ij} \\
 & + \beta_{\mathrm{BA{:}DBH{:}PREC}}\,{\mathrm{BA}}_{ij}\,{\mathrm{DBH}}_{ij}\,{\mathrm{PREC}}_{ij}, \\
u_{kr} &\sim N(0,\sigma_{k}^{2}),\quad k = 0,\ldots,3,\text{ independent}
\end{aligned}
\label{eq:3}
\end{equation}

We fitted the models with the R package glmmTMB (\citealp{brooks2017}) and analysed the residuals with the R package DHARMa (\citealp{hartig2024}). We compared candidate models that were reduced or extended versions of this full model. They differed in whether the climate response was linear or quadratic in each climate variable and whether the interactions of stand basal area with climate included the quadratic climate terms. This gave eight candidate models per species (\hyperref[fig:S4]{Figure S4}). The best candidate model per species was chosen by BIC (\citealp{raftery1995}), as in \citet{kaber2023}. All results are based on the candidate model that BIC selected for each species. All models were fitted in R version 4.5.0 (\citealp{rcoreteam2025}). Random slopes with an estimated standard deviation below 0.01 on the log hazard scale were dropped. If the Hessian of the fit was not positive definite, the slope with the smallest standard deviation was dropped. Both steps were repeated until neither applied, before model selection (\citealp{bates2015}; \citealp{matuschek2017}; \hyperref[fig:S4]{Figure S4}). Of the 11 taxa with the most tree observations, this applied only to \emph{Tilia cordata}, for which the random slopes of competition and of its interaction with tree size were removed.

\subsubsection{Effects on the log hazard scale}\label{effects-on-the-log-hazard-scale}

We compared the observed patterns with our expectations (\hyperref[fig:1]{Figure 1}) through differences of the log annual hazard (log hazard ratios) predicted by the fitted models. An effect was defined as the difference between two predictions of the same model at prediction values that differ in one variable. As in \hyperref[eq:3]{Equation 3}, all predictor variables were standardised. The competition effect is the change in the log annual hazard from an open to a dense stand at a fixed diameter. The two stand densities were the species' 5th and 95th percentile of basal area, \({\mathrm{BA}}_{\mathrm{open}}\) and \({\mathrm{BA}}_{\mathrm{dense}}\), the same in every climatic position. We defined the lower mortality of a large tree compared with a small tree at the same level of competition as the large-tree survival advantage. It is the log hazard of the small tree minus that of the large tree, so it is positive when large trees have a higher survival. The large-tree competition advantage is the competition effect of the small tree minus that of the large tree. It is positive when the mortality of large trees increases less from an open to a dense stand than that of small trees. All three shared one reference tree, a large tree at the species' median competition in the climate of the same climatic position. The two predictions in a pair used the same climate and the same reserve, so those terms cancel and only the difference of log hazards \(\theta\) remains. Its exponential \(\exp(\theta)\) is the hazard ratio. For the competition effect the difference is

\begin{equation}
\begin{aligned}
\theta_{c}(\mathrm{DBH}) &= \eta(\mathrm{DBH},{\mathrm{BA}}_{\mathrm{dense}}) - \eta(\mathrm{DBH},{\mathrm{BA}}_{\mathrm{open}}) \\ &= \Delta \mathrm{BA}\,(\beta_{\mathrm{BA}} + \beta_{\mathrm{BA{:}DBH}}\, \mathrm{DBH} + \beta_{\mathrm{BA{:}DDS}}\,{\mathrm{DDS}}_{c} + \beta_{\mathrm{BA{:}PREC}}\,{\mathrm{PREC}}_{c} \\
 & + \beta_{\mathrm{BA{:}DBH{:}DDS}}\, \mathrm{DBH}\,{\mathrm{DDS}}_{c} + \beta_{\mathrm{BA{:}DBH{:}PREC}}\, \mathrm{DBH}\,{\mathrm{PREC}}_{c})
\end{aligned}
\label{eq:4}
\end{equation}

where \(\Delta \mathrm{BA} = {\mathrm{BA}}_{\mathrm{dense}} - {\mathrm{BA}}_{\mathrm{open}}\), and \({\mathrm{DDS}}_{c}\) and \({\mathrm{PREC}}_{c}\) are the median climate of the plots in climatic position \(c\). The terms in the bracket make the competition effect vary with the diameter of the tree, with the climate and with both at once, so a species has a competition effect along the diameter gradient at every climatic position. Where the selected model of a species included the quadratic climate terms in the interactions with stand basal area, the bracket also contained these terms. We computed these contrasts with the marginaleffects package (\citealp{arelbundock2024}), with delta-method standard errors.

Competition and tree size varied between trees within a plot, whereas climate varied almost only between reserves. A change between climates therefore compares reserves and can carry their differences (Limitations).

\subsubsection{Summaries over species}\label{summaries-over-species}

Each effect was estimated per species. A change between climates is an effect in the cold and wet, warm and dry, or warm and wet climatic position minus the same effect in the central climate. Numbers over all species in the text and in Figures \hyperref[fig:3]{3} and \hyperref[fig:4]{4} are means of the species' estimates, each species weighted by its number of reserves in the climatic position. Their 95\% confidence intervals were derived from a bootstrap over species (2,000 resamples). Statements about single species use the species' own 95\% confidence interval. We call an effect or a change significant when its 95\% confidence interval excludes zero. We also expressed the effects in the central climate as differences in annual mortality in percentage points (\hyperref[fig:3]{Figure 3}). These differences hold for a typical reserve, with the random effects set to zero, and a one-year interval. Their 95\% confidence intervals came from 4,000 draws of the fixed effects. Small and large trees can rank differently in annual mortality and in log hazard ratios. Large trees start from a much lower annual mortality, so the same hazard ratio means fewer additional deaths for a large than for a small tree. We compared climates on the log hazard scale, because a log hazard ratio does not depend on the mortality level of a reserve.

\subsubsection{Mortality response along climatic gradients}\label{mortality-response-along-climatic-gradients}

Mortality predicted along the climatic gradients (\hyperref[fig:S5]{Figure S5}) carries a 95\% prediction interval for a tree in an unobserved reserve. This interval applies to the level of mortality only, because the reserve effect cancels in a log hazard ratio.

\subsubsection{Predictive power}\label{predictive-power}

The predictive power is the area under the receiver operating characteristic curve (AUC; 0.5 is chance and 1 is perfect separation) for death within the inventory interval, with the reserve effects and without them. \hyperref[fig:S4]{Figure S4} compares both with ranking trees by the length of the inventory interval alone. Longer intervals contain more deaths (\citealp{kohyama2018}), so this comparison shows to which extent the AUC is influenced by the interval length alone, without any tree, stand or climate information. Only the part of the AUC above that of interval length alone reflects what tree size, competition and climate add to the prediction of mortality.

\section{Results}\label{results}

Our results show deviations from general patterns of tree mortality along climatic gradients. Under each climate other than the central climate, at least one change was significant (\hyperref[fig:4]{Figure 4}). Under warm and dry conditions, the competition effect on small trees was larger than in the central climate (mean change 0.33, 95\% bootstrap interval {[}0.11, 0.58{]}). It was positive for 14 out of 20 species. The survival advantage of large trees was also larger under warm and dry conditions (0.47 {[}0.15, 0.72{]}). Both changes were opposite to our expectations (\hyperref[fig:1]{Figure 1}). The large-tree competition advantage did not change detectably under warm and dry conditions (0.96 {[}\ensuremath{-}0.14, 1.84{]}).

\begin{figure}[tbp]
\centering
\includegraphics[width=\linewidth]{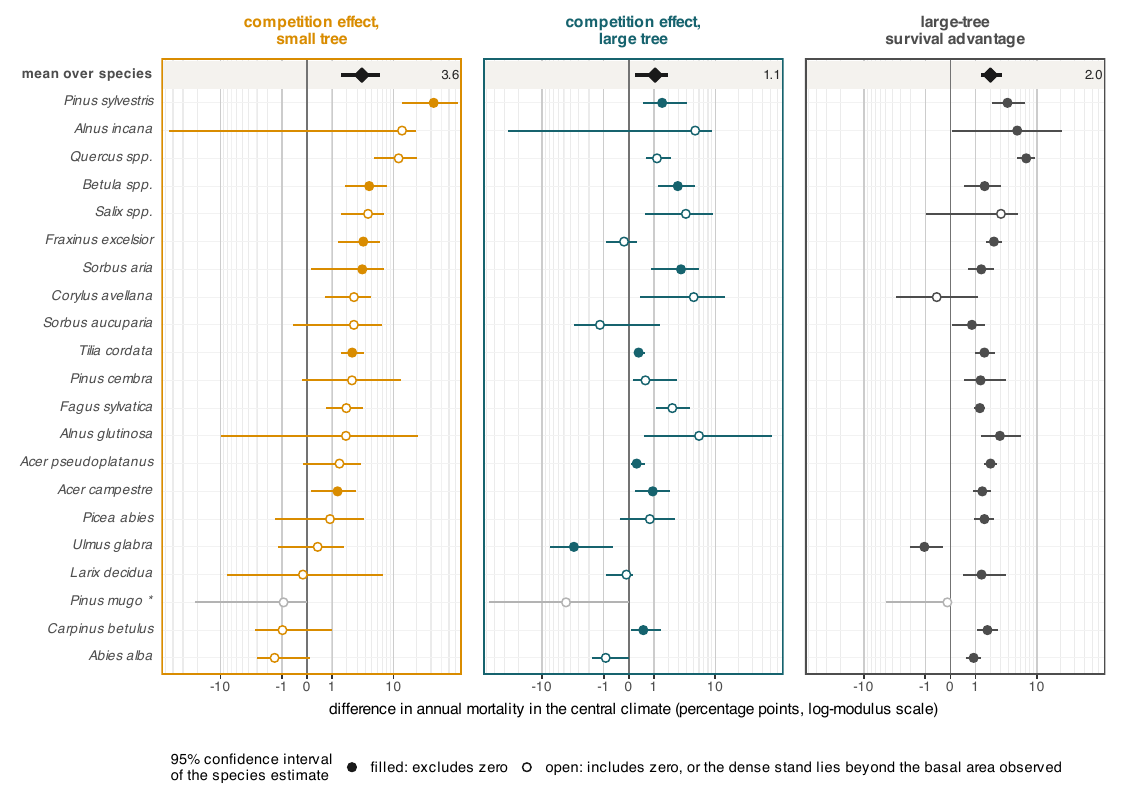}
\caption[]{Competition effects and the large-tree survival advantage in the central climate, as differences in annual mortality, for all 21 species. Competition effect: the annual mortality in a dense minus an open stand (the species\textquotesingle{} 95th and 5th percentile of stand basal area), for the small tree (10 cm, amber) and the large tree (teal). Large-tree survival advantage: the annual mortality of the small minus the large tree, both at the species\textquotesingle{} median stand basal area. The values hold for a typical reserve and a one-year interval (Methods). Points and bars: species estimates with their 95\% confidence interval, filled where it excludes zero and the species\textquotesingle{} dense stand lies within the basal area observed in the central climate. Diamond, bar and number: the mean over species weighted by their reserves, with its 95\% bootstrap interval. Species are sorted by the competition effect on small trees. The axis has a log-modulus scale, sign(x) log(1 + \textbar x\textbar), so equal distances do not mean equal differences: the grid has a line at every percentage point from 1 to 10 and at every ten from 10 to 60. The same effects as log hazard ratios are in \hyperref[fig:S7]{Figure S7}. * \emph{Pinus mugo} (grey): its reserves differ so much (standard deviation of the reserve intercepts 4.5) that a typical reserve stands for none of them, so its values have no meaning on this scale; it is not counted in the mean.}
\label{fig:3}
\end{figure}

Under cold and wet conditions, the mortality of small and large trees was more similar than in the central climate. The survival advantage of large trees was smaller (\ensuremath{-}0.49 {[}\ensuremath{-}0.66, \ensuremath{-}0.26{]}). The competition effect on small trees was also smaller in most species (14 of 21), although the mean change was uncertain (\ensuremath{-}0.34 {[}\ensuremath{-}0.71, 0.01{]}). For small trees, this was the direction expected from the stress-gradient hypothesis. For large trees, we expected no change in the survival advantage.

Under warm and wet conditions, the mortality of large trees depended much less on stand density. Their competition effect was smaller than in the central climate (\ensuremath{-}1.35 {[}\ensuremath{-}2.95, \ensuremath{-}0.12{]}), and this was the only climate in which it differed detectably. We expected little change here, because warmth without water shortage is hardly a stress. Small trees showed no detectable change (0.34 {[}\ensuremath{-}0.11, 0.82{]}). In this climate, competition therefore mattered mainly for small trees, and the large-tree competition advantage was larger (1.68 {[}0.43, 3.22{]}; \hyperref[fig:4]{Figure 4}). This was its only detectable change. \emph{Fagus sylvatica} had the largest single change. Without it, both mean changes were about half as large, and their intervals still excluded zero. Warm and wet conditions had the fewest reserves.

Despite these deviations, higher mortality in dense stands remained the rule. Small trees died more often in dense stands than in open stands in every climate. Large trees did so in the central climate and under cold and wet conditions, and under the two warm conditions their mean competition effect was uncertain. Lower mortality in dense stands, which the stress-gradient hypothesis allows under strong stress, was rare, and half of the cases were in \emph{Pinus mugo} (\hyperref[fig:S7]{Figure S7}).

\begin{figure}[tbp]
\centering
\includegraphics[width=\linewidth]{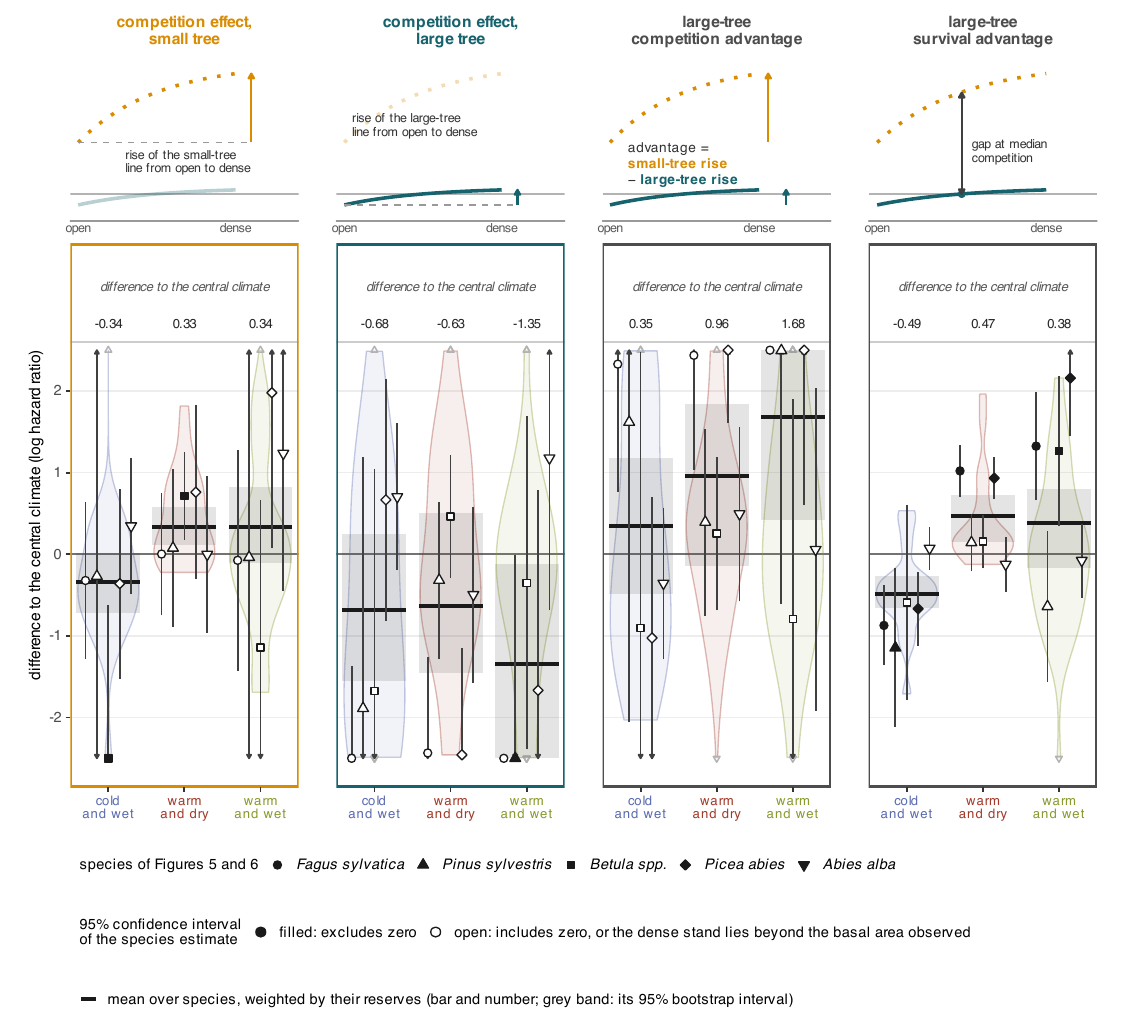}
\caption[]{The changes of the competition effects and of the two advantages of large trees between climates, over all 21 species. One block per quantity; the small diagram above each block shows what it measures, with the stylised lines of \hyperref[fig:1]{Figure 1b} for the central climate: the competition effect is the rise of the log hazard from an open to a dense stand, for the small (amber) and the large tree (teal); the large-tree competition advantage is the small-tree rise minus the large-tree rise; the large-tree survival advantage is the gap between the two lines at median competition. Both advantages are positive when the large tree has the lower mortality or the weaker competition effect. Within each block, the three columns show the difference to the central climate under cold and wet, warm and dry, and warm and wet conditions (zero: no change). The effects in the central climate are shown in \hyperref[fig:3]{Figure 3} as differences in annual mortality and in \hyperref[fig:S7]{Figure S7} as log hazard ratios. Pale violins: the spread of the estimates of all species (kernel density, cut at the axis); grey triangles: estimates beyond the axis. Thick bar and number: the mean over species weighted by their reserves; grey band: its 95\% bootstrap interval. A change is significant where the band does not cover zero. Shapes with whiskers: the five species of Figures \hyperref[fig:5]{5} and \hyperref[fig:6]{6} with their 95\% confidence interval of the fixed effects, filled where it excludes zero and the species' dense stand lies within the basal area observed in the climatic position. Every species with its interval is shown in \hyperref[fig:S7]{Figure S7}. The means include \emph{Pinus mugo}, which \hyperref[fig:3]{Figure 3} leaves out.}
\label{fig:4}
\end{figure}

Among the average effects, the species differed widely. The effect changes between climatic conditions varied more between species than the mean changes themselves (standard deviation over species 0.5 to 2.5, against mean changes of 0.3 to 1.7 in absolute value), and in every quantity and climate the confidence intervals of some species did not overlap (\hyperref[fig:4]{Figure 4}, \hyperref[fig:S7]{Figure S7}). The largest mean changes, both under warm and wet conditions, also varied most between species. For the smaller changes under warm and dry and under cold and wet conditions, the species had the most similar values. The general sensitivity also translated into a more pronounced species-specific response under different climates. Warm and wet conditions had the fewest reserves, so part of this spread may reflect uncertainty. In single species, 69 of 248 changes had intervals that excluded zero, so the mean changes describe a common tendency across species (\hyperref[fig:S7]{Figure S7}). For small trees, these changes mostly had the direction of the mean change.

\subsection{Competition effect and large-tree survival advantage}\label{competition-effect-and-large-tree-survival-advantage}

\begin{figure}[tbp]
\centering
\includegraphics[width=\linewidth]{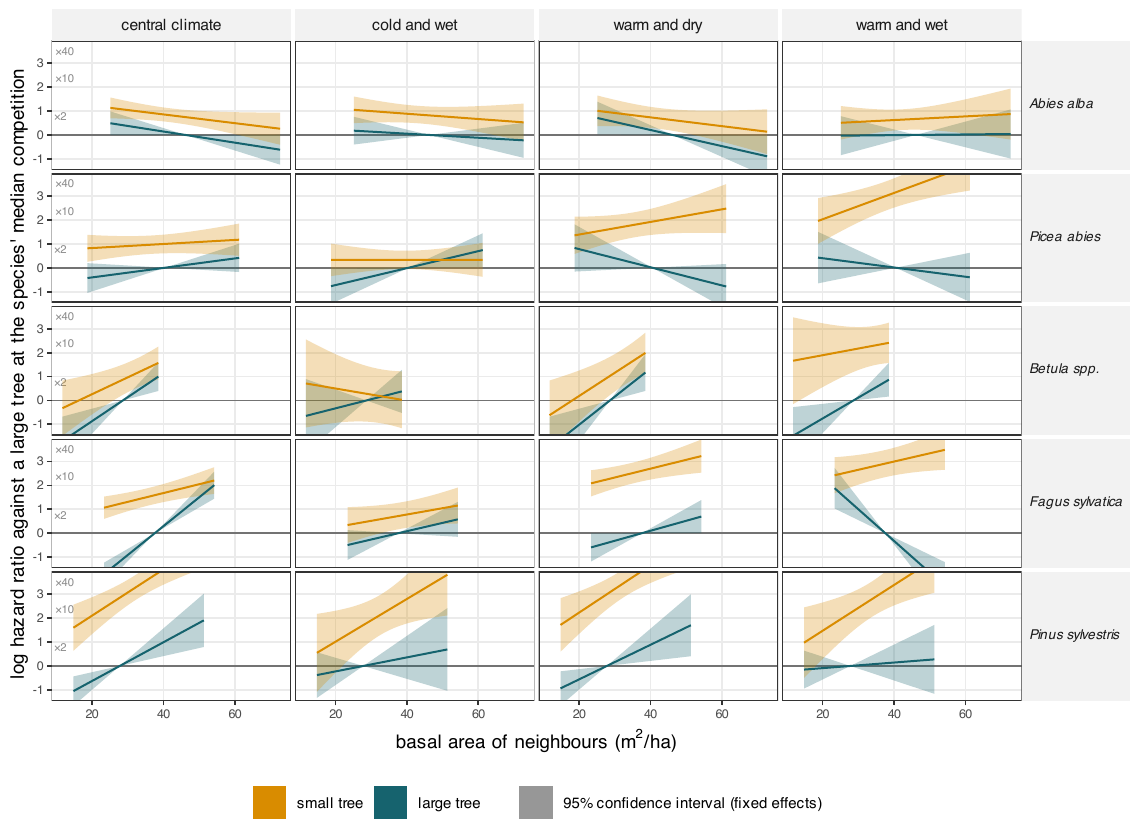}
\caption[]{Change of the mortality hazard with increased competition for small and large trees across different climates and species. Each curve represents the log hazard ratio against a large tree at the species' median competition within the same climate and reserve; a rising curve means higher mortality in denser stands, a falling curve lower mortality in denser stands. Amber: small tree (10 cm); teal: large tree (\hyperref[fig:S2]{Figure S2}). The \ensuremath{\times}2, \ensuremath{\times}10, and \ensuremath{\times}40 mark doubling, tenfold, and fortyfold increase of the hazard compared to a large tree under median competition. The solid line represents the estimate and the transparent band the 95\% confidence interval of the fixed effects. The axis is cut at \ensuremath{\times}40. Each curve covers only the competition observed in that climate. All species are shown in \hyperref[fig:S6]{Figure S6}.}
\label{fig:5}
\end{figure}

In the central climate, the three general patterns were present (\hyperref[fig:3]{Figure 3}, \hyperref[fig:5]{Figure 5}, \hyperref[fig:S7]{Figure S7}). Mortality was higher in dense stands for both tree sizes, and at median competition, small trees had about a five times higher hazard than large trees.

The competition effect was related to shade tolerance only at the extremes. \emph{Abies alba}, the most shade-tolerant species, had no detectable competition effect in the central climate. Among the five species of \hyperref[fig:5]{Figure 5}, the shade-intolerant \emph{Pinus sylvestris} and \emph{Betula} spp. had the largest competition effects on small trees, and \emph{Fagus sylvatica} on large trees. Across the other species, there was no consistent relation.

\begin{figure}[tbp]
\centering
\includegraphics[width=\linewidth]{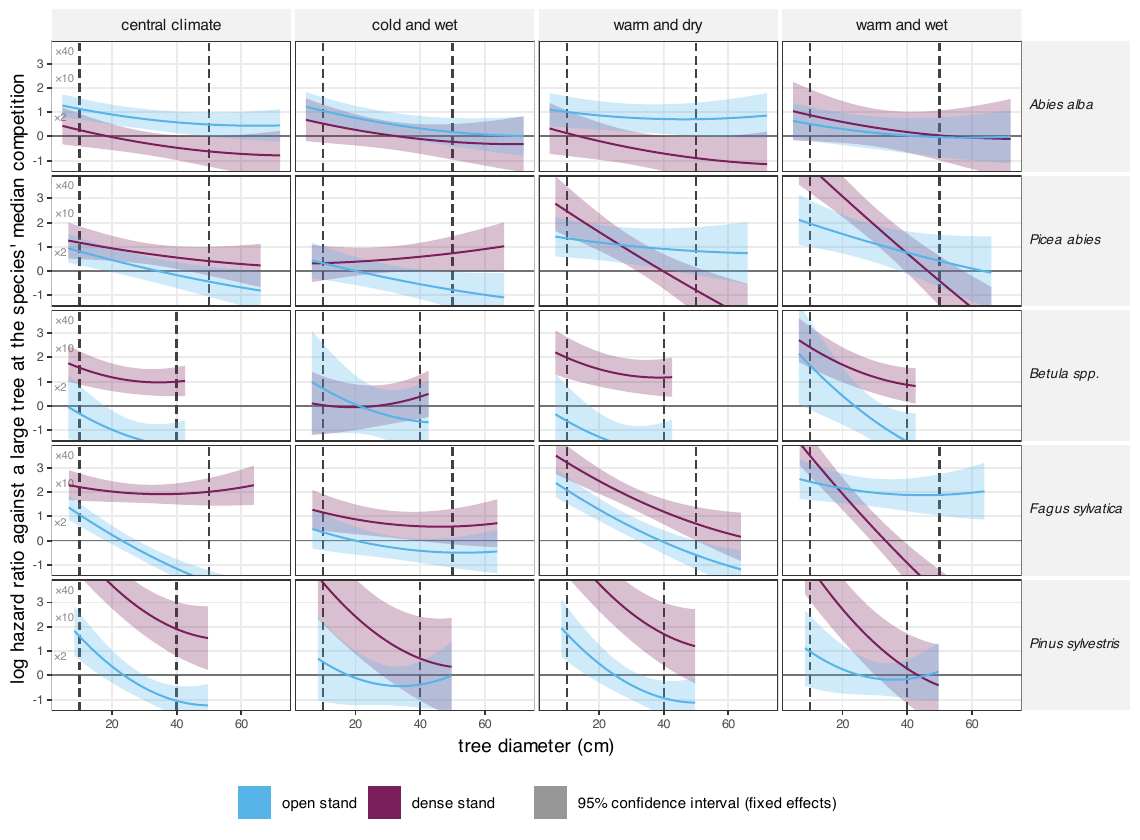}
\caption[]{The large-tree survival advantage along tree diameter. One column per climatic position and one row per species. Each curve is the log hazard ratio of a tree of that diameter against a large tree at the species' median competition, in an open (light) and in a dense stand (dark), the species' 5th and 95th percentile of neighbour basal area. A decreasing curve means the hazard is lower for larger trees, so the height of the curve above zero is the survival advantage of a large tree over a tree of that diameter. The dashed verticals mark the small tree (10 cm) and the species' large tree (\hyperref[fig:S2]{Figure S2}). Bands, axes, columns and the order of the species as in \hyperref[fig:5]{Figure~5}.}
\label{fig:6}
\end{figure}

Large trees kept their survival advantage in every climate. It was positive, with an interval excluding zero, in most species at every climatic position (Figures \hyperref[fig:4]{4} and \hyperref[fig:6]{6}; all species in Figures \hyperref[fig:S7]{S7} and \hyperref[fig:S8]{S8}). The exceptions were \emph{Ulmus glabra} in the central climate and under cold and wet conditions and the shrub \emph{Corylus avellana} under warm and wet conditions, whose large trees died more often than their small trees (Figures \hyperref[fig:3]{3} and \hyperref[fig:S7]{S7}). In dense stands, small trees died about twice as often as in open stands, and large trees died about five times as often. Because large trees rarely die, five times as often still meant fewer additional deaths: 1.1 per 100 trees and year, against 3.6 for small trees (\hyperref[fig:3]{Figure 3}). In most species, the competition effects of small and large trees did not differ detectably on the log hazard scale.

The in-sample AUC, which measures how well a model separates dead from surviving trees, was 0.68 to 0.84 with the reserve effects (fair to good). Without reserve effects, it was 0.53 to 0.76, so a large part of the predictive power came from the differences between reserves. For \emph{Betula} spp. and \emph{Picea abies}, the model without the reserve effects ranked trees worse than the length of the inventory interval alone (\hyperref[fig:S4]{Figure S4}).

\section{Discussion}\label{discussion}

We showed that the relationship between competition and tree mortality was sensitive to climate. Under warm and dry conditions, the competition effect on small trees was larger, and so was the survival advantage of large trees. Both changes were opposite to our expectations. Under cold and wet conditions, the mortality of small and large trees was more similar, and small trees of most species were less affected by competition. Under warm and wet conditions, the mortality of large trees depended much less on stand density. Across all climates, higher mortality in dense stands remained the rule, and lower mortality in dense stands was rare (\hyperref[fig:4]{Figure 4}). Under cold and wet conditions, the smaller competition effect on small trees of most species had the direction expected from the stress-gradient hypothesis and its extensions (\citealp{bertness1994x}; \citealp{callaway1997x}; \citealp{maestre2009}), although the mean change was uncertain. The smaller survival advantage of large trees under these conditions was not expected. Under warm and dry conditions, where small and large trees compete for the same water, we found no indication of the weaker competition expected under stress. Instead, the competition effect on small trees was larger. Our competition effect describes the intensity of competition in the sense of \citet{welden1986x}, that is, how much the mortality of a tree changes with stand density. The importance of competition relative to other causes of death can be smaller, for example where trees die during droughts in open and dense stands alike.

\subsection{Tree mortality is higher in dense stands across climates and exceptions are rare}\label{tree-mortality-is-higher-in-dense-stands-across-climates-and-exceptions-are-rare}

Established trees rarely had lower mortality in dense stands. Higher mortality in dense stands is expected from self-thinning (\citealp{reineke1933}; \citealp{yoda1963}). Our results provide estimates of the differences in mortality between climates and between small and large trees. Where an effect of stand density was detectable, the hazard was mostly higher in denser stands, also under stressful climatic conditions (Figures \hyperref[fig:4]{4} and \hyperref[fig:5]{5}). This contrasts with the synthesis of \citet{he2013}, in which interactions were more often positive under stress, with survival as the response. In this latter study, however, effect sizes were defined as the difference between plants with and without any neighbours, whereas even our most open stand is still a forest, so our study measures the effect of additional neighbours. Moreover, the beneficiaries in their synthesis were mostly juveniles in short-term studies, whereas our `small tree' is an established tree observed over decades. A treatment without neighbours is not possible in natural forests, so we did not test the SGH formally but used its basic idea to derive expectations for how the competition effect on mortality changes along climatic gradients. The facilitation known from drier forests applies to regeneration. For example, in dehesas, the open woodlands of the Iberian Peninsula, shrubs facilitate oak seedlings through shade and protection from herbivores, whereas the established trees compete for water and act as sinks for regeneration (\citealp{smit2008}; \citealp{pulido2010}).

Beyond the Mediterranean case, facilitation under stress is documented mainly for seedlings and saplings (\citealp{castro2004}; \citealp{callaway1998}), and the net effect of neighbours is positive for small plants and neutral or negative for larger ones (\citealp{callaway1997x}; \citealp{miriti2006}; \citealp{urza2019}). Small trees in our study have passed the stage at which shelter matters most. Half of the few cases of lower mortality in dense stands came from Pinus mugo, which occurred in only a few of our reserves, so these cases were covered by little data.

\subsection{The competition effect on small trees was larger under warm and dry conditions and was smaller in most species under cold and wet conditions}\label{the-competition-effect-on-small-trees-was-larger-under-warm-and-dry-conditions-and-was-smaller-in-most-species-under-cold-and-wet-conditions}

In the central climate, the hazard was higher in denser stands for both target tree sizes. However, on the log hazard scale we did not find the size asymmetry of competition for light that we assumed for the central climate (\hyperref[fig:S7]{Figure S7}). In annual mortality, the difference between dense and open stands was larger for small trees (\hyperref[fig:3]{Figure 3}). Cold is a stress that a canopy can buffer without competing with small understorey trees for water. Competition for resources may also be weaker under cold conditions, because trees grow less and the growing season is shorter. The weaker competition effect on small trees of most species under cold and wet conditions is in line with the direction predicted for non-resource stress (\citealp{maestre2009}; \citealp{michalet2014}). However, the mean change was uncertain, mortality was still higher in dense stands on average and lower mortality in dense stands was rare. Under warm and wet conditions, the competition effect on small trees did not change detectably, so the data do not show lower mortality in dense stands under warm and wet conditions. The underlying mechanisms are documented for forests. Neighbours reduce temperature extremes, vapour pressure deficit and radiation below the canopy (\citealp{defrenne2019}; \citealp{zellweger2020}; \citealp{haesen2021}), and the canopy cools itself by transpiring (\citealp{drake2018}).

From competition for light alone, the opposite would be expected. The densest stands in our data were in the two wet climates, and for growth, competition for light is most size-asymmetric in dense stands and under conditions that promote growth (\citealp{pretzsch2010x}; \citealp{kunstler2011}). If this pattern for growth also applied to mortality, the competition effect on small trees would be strongest under cold and wet conditions. Late frost could contribute to this difference. Understorey trees flush earlier than the canopy and are more exposed to late frost (\citealp{augspurger2003x}; \citealp{vitasse2014}), and night minima are higher under a closed canopy (\citealp{langvall2001x}; \citealp{bianchi2019}). In shelterwoods, \citet{agestam2003} and \citet{reventlow2023} found frost damage on small trees in open stands, but none under the overstorey. After a late frost, however, trees mostly grow less in that year and recover within a few years (\citealp{principe2017}; \citealp{vitasse2019}). Repeated frost damage may still matter for mortality, because trees whose growth declines over several years die more often (\citealp{bigler2003x}; \citealp{cailleret2017}). The protection of the canopy against late frost may therefore explain only part of the smaller competition effect under cold and wet conditions.

For small trees, water shortage is a resource stress, because neighbours compete for the same water. Under warm and dry conditions, the competition effect on small trees was larger on average. Under warm and wet conditions, the change had the same direction but was uncertain, so heat may contribute besides water shortage. Shade does not reduce competition for water when water is already a limiting factor (\citealp{davis2019}; \citealp{greiser2024}; \citealp{meyer2022}). Competition for light is size-asymmetric, because the canopy shades the understorey, whereas competition for water affects under- and overstorey, because large and small trees partly use the same soil water, although large trees have larger root systems (\citealp{schwinning1998x}; \citealp{coomes2000x}). A small tree under a canopy is therefore not protected from water shortage, and across Europe the mortality of suppressed trees is higher under drought (\citealp{kulha2023}). \citet{beauchamp2025} found that the effect of light competition on survival weakens towards the dry end of species' climatic niches. Our result differs, because basal area also includes competition for water, which a light index does not measure. A light index measures shading, and water demand is lower in shade, but this does not compensate for the water used by neighbours (\citealp{holmgren2012}).

For large trees under warm and dry conditions, the competition effect did not change detectably, but the large-tree survival advantage was larger (\hyperref[fig:4]{Figure 4}). This was opposite to our expectation, which we derived from studies in which large trees were most affected by drought events (\citealp{bennett2015}; \citealp{stovall2019}), although suppressed trees can be more affected in some forests (\citealp{grote2016}). Three explanations are possible for the lower mortality of large trees under warm and dry conditions in our data. First, our climate variables are long-term means. They describe the long-term climate that small trees experience, but they do not capture the severe drought events during which large trees most likely die. In Scots pine, the growth of small trees was limited by a dry climate and that of large trees by single dry years (\citealp{zang2012}). Second, an apparent effect of tree size can arise when large and small trees come from different stands. \citet{stephenson2020x} showed this for the Californian drought, where large and small trees differed in the species and stands they came from. Our models compared trees within a species and partly within reserves, but large trees under warm and dry conditions may still come from stands with lower mortality. Third, the large trees standing there today are survivors of earlier droughts, so they may be pre-selected for drought tolerance, and trees at the dry end of a species' range are adjusted to it in their growth and hydraulics (\citealp{cavin2017x}; \citealp{muffler2020}; \citealp{olson2018}). Under warm and dry conditions, the changes of the competition effect for small trees were opposite to our expectations, whereas those for large trees were mostly uncertain (\hyperref[fig:4]{Figure 4}, \hyperref[fig:S7]{Figure S7}).

Ontogeny is expected to modify the stress-gradient hypothesis (\citealp{callaway1997x}; \citealp{schiffers2006x}; \citealp{armas2013}) but in earlier research this has been tested mainly for nurse-plant juveniles (\citealp{leroux2013}; \citealp{urza2019}). A change of the sign of the neighbour effect with tree size is known for growth along Europe's climate (\citealp{madrigalgonzlez2016}) and in New Zealand (\citealp{coomes2007x}). We investigated it for mortality and separated the types of stress. In the same reserves, young trees were sheltered more under cold than under dry conditions (\citealp{kaber2023}). The contrast between cold and dry conditions was qualitatively comparable for regeneration and mortality.

\subsection{Neighbourhood interactions are species-specific and the SGH only partly matches observed demographic dynamics in natural forests}\label{neighbourhood-interactions-are-species-specific-and-the-sgh-only-partly-matches-observed-demographic-dynamics-in-natural-forests}

Once the effects of competition and tree size were allowed to differ between reserves, few changes in single species were detectable (\hyperref[fig:S7]{Figure S7}). The effect of competition differed between reserves of the same species (\hyperref[fig:S4]{Figure S4}), so species-specific patterns along climate need many more reserves per species before the extended SGH can explain them.

On average across species, the competition effect differed between climates, but the estimates of single species deviated from this average by more than the average change itself. For predictions of forest dynamics under climate change, a model therefore needs both the average change across species and the deviation of each species from it. A single climate modifier of competition for all species would capture the average change but misjudge many single species. Shade tolerance alone did not explain these deviations, so the traits that determine them are encoded within the demographic tradeoffs and environmental niches of individual tree species (\citealp{ruger2018}).

Generalisation across multiple species also depends on a clear definition of a species' stress. Trees of different species experience different climates as stress, so comparing responses across species requires defining stress within each species' own climate, as our species-specific climatic envelopes aim to do (\citealp{he2014x}; \citealp{liancourt2017}). \citet{maestre2009} expected the outcome to depend on whether a species is a competitor or a stress tolerator (C vs. S strategies; cf. \citeauthor{grime1977}, \citeyear{grime1977}). In the central climate, shade tolerance matched the competition effect only at its extremes. A single tolerance value per species, derived from seedlings and saplings (\citealp{niinemets2006}; \citealp{kunstler2009}), cannot capture the many traits and mechanisms that determine how a tree responds to its climate (\citealp{holmgren2012}; \citealp{ameztegui2017}; \citealp{anderegg2016}).

\subsection{Limitations}\label{limitations}

Our results come with two statistical caveats. (1) The mortality of a tree in an unobserved reserve varied more than climate explained (\hyperref[fig:S5]{Figure S5}), because the reserve effects absorb site, disturbance and inventory design, in line with size and competition explaining more of survival than climate elsewhere (\citealp{canham2017x}; \citealp{etzold2019}). (2) The effects of competition and tree size themselves differed between reserves, and the random slopes propagate these differences into the confidence intervals. Their precision is therefore set by the number of reserves (\citealp{giesselmann2022x}). More trees in the same reserves would not narrow these intervals. Only more reserves and longer records would, which is an argument for long-term monitoring of unmanaged forests.

We have no universal measure of the vertical or horizontal arrangement of trees. The neighbourhood of each tree is not captured directly but approximated by plot-level stand basal area, which does not distinguish larger from smaller neighbours. This approximation is closer in small than in large plots. Adding the basal area of larger trees (BAL), which separates larger from smaller neighbours, left the changes of the competition effect between climates in the same direction (\hyperref[fig:S9]{Figure S9}).

Four features of the data also limit the interpretation of the effects. (1) Neighbourhoods are not randomised, so the effects are correlative and cannot be interpreted as causal (\citealp{canham2004}; \citealp{hulsmann2018}). (2) A change between climates compares competition effects across reserves, so it can be affected by reserve differences in threshold, inventory protocol or disturbance. Competition was measured on whole plots (Methods), so it describes the stand and does not capture the neighbourhood of a single tree, especially in large plots. When the competition effect could vary with plot size and was evaluated for a common plot size, every mean change between climates kept its direction of effect and every change whose interval excluded zero still did so (\hyperref[fig:S9]{Figure S9}). (3) A dense stand affected by disturbances during a long inventory interval yields many deaths at high basal area, which the competition effect cannot separate from suppression. This can be the cause of the low predictive power for \emph{Picea abies}, which is most affected by bark beetle outbreaks (\hyperref[fig:S4]{Figure S4}). (4) The climatic positions are the ends of the sampled climatic range (\hyperref[fig:S3]{Figure S3}), and the reserves do not reach the cold and the dry ends of most species' distributions, such as the arctic or the dry treeline. The off-diagonal positions had few reserves in several species, the cold and dry corner was not evaluated although cold and drought interact (\citealp{mayr2003}; \citealp{kreyling2012}; \citealp{charrier2021}), and the species' dense stand lay beyond the basal area observed in a climatic position in many combinations, most of them in the warm and dry climatic position (the pale points of \hyperref[fig:S7]{Figure S7}). Species with little or no extrapolation showed the same change. Warm and wet conditions had the fewest species-by-reserve combinations, mostly from the Swiss lowlands. We kept them because they separate the effect of heat from that of water shortage, which matters for forests that become warmer without becoming drier. The analysis included no seedlings, and long-term climate means cannot resolve single events.

Tree size also mixes ontogeny with climate history: a large tree established under the climate of decades ago, a small tree under today\textquotesingle s climate. Across European inventories, ontogeny and range shifts under climate change can lead to the same divergence between juvenile and adult trees, and static data cannot tell the two apart (\citealp{heiland2022}). Repeated inventories reduce this problem, but separating ontogeny from climate history for established trees requires following individuals from small to large, which even the oldest reserves rarely cover. Transplant studies follow seedlings under set climate and competition across a species' elevational range and find the interaction between adults and juveniles switching from competition to facilitation at the upper range limit (\citealp{ettinger2017x}), but they end decades before the trees reach the sizes we compare.

\subsection{Conclusions}\label{conclusions}

Under warm and dry conditions, the competition effect on small trees of European species in strict forest reserves was larger, and the survival advantage of large trees was larger. Both changes are opposite to the expectations that we derived from the stress-gradient hypothesis and its extensions. Such deviations from general patterns of tree mortality show that the effect of competition on mortality depends on climate. The effect of competition also differed between reserves of the same species, so these patterns describe a common tendency and may not apply to every reserve.

Stand density remains a key factor in the processes governing tree mortality, and we have shown this in unmanaged forests, where no trees are harvested. To understand how natural succession develops under climate change, long-term monitoring of unmanaged forests must continue and be expanded. More reserves at the ends of the sampled climatic range and records of single drought events would overcome the main limitations of this study. Most importantly, forest models that predict dynamics under climate change require mortality functions in which the effects of competition and tree size differ between climates. Our comparison is spatial, so applying it to future climates assumes that the patterns along today\textquotesingle s climatic gradients also hold over time.

\section{Author contributions}\label{author-contributions}

Conceptualisation: YK and JSt. Data curation: YK. Formal analysis: YK. Methodology: YK, JP, CB and HB. Resources (forest reserve data): MB, KV, KK, JIL, NR, YP, PŠ, TAN, TA, MH, SK, MC, BB, DJ, MK, PM, RM, LS, MS, JSz, OV and TZ. Software: YK. Visualisation: YK. Writing -- original draft: YK. Writing -- review and editing: YK, JP, CB, HB, MB, KV, KK, JIL, NR, YP, PŠ, TAN, TA, MH, SK, MC, BB, DJ, MK, PM, RM, LS, MS, JSz, OV, TZ and JSt.

\section{Funding}\label{funding}

This work was supported by the Bavarian State Ministry of Food, Agriculture and Forestry (grant D03-NWR; MB), the institutional support of the Landscape Research Institute (IP 00027073; KK), the Czech Science Foundation (project 24-11119S; PŠ, and project 27-27703S; DJ), the Slovenian Research and Innovation Agency (project N4-0365; TAN), the Slovak Research and Development Agency (grant APVV-21-0199; SK) and the Scientific Grant Agency of the Ministry of Education of the Slovak Republic (grant VEGA 1/0183/25; SK). The Max Planck Society and the German Centre for Integrative Biodiversity Research (iDiv) Halle-Jena-Leipzig, funded by the German Research Foundation (DFG, FZT 118), partially funded the inventories (NR).

\section{Acknowledgements}\label{acknowledgements}

We thank Eugénie Cateau, Shawn Fraver and Anja Leyman for providing forest reserve data, Georg Frank, Katharina Lapin and Martin Steinkellner (Austrian Federal Research Centre for Forests, BFW) for the Austrian data, and all field crews who measured the forest reserves over the decades.

We used Claude (Anthropic) to edit the language of the manuscript, to check reported numbers against the model output and to write and review parts of the analysis code. All content was checked by the authors, who take full responsibility for it.

\section{Conflict of interest}\label{conflict-of-interest}

The authors declare no conflict of interest.

\section{Data availability statement}\label{data-availability-statement}

The raw forest inventory data are owned by the contributing institutions (\hyperref[tab:S1]{Table S1}) and are subject to third-party restrictions. They are available from these institutions on request. Derived data that reproduce the results will be archived in a public repository with a DOI upon journal publication. Their form will be agreed with the data owners, and they will not disclose individual tree records. The analysis code will be made public and archived on Zenodo with a DOI upon journal publication. The Hainich data are openly available (\citealp{schorn2026}, iDiv data portal, doi:10.25829/idiv.3597-5sy386). Climate data are from CHELSA V2.1 (\citealp{karger2017}).

\clearpage
\section{Supporting Information}\label{supporting-information}
\setcounter{figure}{0}\renewcommand{\thefigure}{S\arabic{figure}}\captionsetup{labelsep=period}

\subsection{Table S1. Death coding per data set}\label{tab:S1}

Recording of dead trees by data set. A death event is a tree alive at one inventory and dead or no longer listed at the next. A tree missing between two inventories in which it is alive counts as alive; after a missing inventory, a recorded death is dated to the first inventory in which the tree is missing. The last column counts death events in the merged inventories (all species and sizes) that were recorded as dead and that were inferred because the tree was no longer listed (28\% of all death events). Thresholds are the smallest recorded dbh; stand basal area uses 7 cm in every reserve (Methods). Data sets: bfw, Austrian Research Centre for Forests (BFW); culs, Czech University of Life Sciences Prague; fvabw, Forest Research Institute of Baden-Württemberg; iberbas, Institute of Biodiversity and Ecosystem Research, Bulgarian Academy of Sciences; idiv, German Centre for Integrative Biodiversity Research (iDiv), Hainich plot; inboSPI, Research Institute for Nature and Forest (INBO), Belgium; lri, Landscape Research Institute, Czech Republic; lwf, Bavarian State Institute of Forestry; nwfva, Northwest German Forest Research Institute; rnf, Réserves Naturelles de France; swe1, Gardfjället reserve, Sweden; tuzvo, Technical University in Zvolen; uh, University of Helsinki; ul, University of Ljubljana; unipd, University of Padova; unito, University of Turin; urk, University of Agriculture in Krakow; wsl, Swiss Federal Institute for Forest, Snow and Landscape Research (WSL); wsluholka, WSL and Carpathian Biosphere Reserve (Uholka); wuls, Warsaw University of Life Sciences.

\begin{small}
\begin{longtable}{@{}>{\raggedright\arraybackslash}p{0.10\linewidth}>{\raggedright\arraybackslash}p{0.24\linewidth}>{\raggedright\arraybackslash}p{0.24\linewidth}>{\raggedright\arraybackslash}p{0.12\linewidth}>{\raggedright\arraybackslash}p{0.15\linewidth}@{}}
\toprule
\textbf{Data set} & \textbf{Death recorded as} & \textbf{Tree no longer listed} & \textbf{Threshold (cm)} & \textbf{Deaths recorded / inferred} \\
\midrule
\endhead
\bottomrule
\endlastfoot
bfw & status code; dead trees stay listed & death & none (smallest 1.8) & 299 / 1 \\
culs & status code & death; trees below 10 cm or without dbh are dropped & 10 & 1,819 / 415 \\
fvabw & decay class (alive or four dead classes) & death & 7 & 2,141 / 3,013 \\
iberbas & entry 'dropped out' & death & 6 & 991 / 8 \\
idiv (Hainich) & status code (alive, dead, missing) & death (status missing) & 7 & 1,706 / 105 \\
inboSPI & status code & death & 5 & 886 / 2,342 \\
lri & status code (alive, dead) & death & 10 & 6,411 / 1,126 \\
lwf & decay class (alive or four dead classes) & death; only plot pairs with consistent tree lists & 7 & 1,372 / 6,791 \\
nwfva & status code, standing trees & death; a fallen tree leaves the list & 7 & 13,062 / 14,024 \\
rnf & listed among the standing dead trees & death & 7.5 & 1,244 / 1,565 \\
swe1 & status code & death; trees below 5 cm are dropped & 5 & 83 / 2 \\
tuzvo & dead flag per inventory, recorded once & death & 2 (Rožok 6 until 2018) & 1,229 / 1 \\
uh & status code, including 'not found' & death & 10 & 32 / 5 \\
ul & status code & death & 5 & 1,661 / 5 \\
unipd & status code per site & death & 1 & 1,050 / 13 \\
unito & entry 'snag', 'stump' or 'log' & death & 7.5 & 234 / 53 \\
urk & status code (no status at Pieniny) & death & 7 & 266 / 356 \\
wsl & status code, including 'disappeared' & death & mostly 4 (0 to 8) & 48,970 / 7,299 \\
wsluholka & status code, including 'not found' & death & 6 & 406 / 196 \\
wuls & status code; dead trees stay listed & no event (follows a recorded death) & 5 & 13,789 / 0 \\
\midrule
\textbf{All} &  &  &  & \textbf{97,651 / 37,320} \\
\end{longtable}
\end{small}

\subsection{Figure S1. The areas of the inventory plots}\label{figure-s1.-the-areas-of-the-inventory-plots}

The analysis used 881 inventory plots with a median area of 0.91 ha (5th to 95th percentile 0.25 to 2.55 ha, range 0.20 to 5.52 ha). Plot area depends on the inventory design of each institution. The plots of nwfva and lwf are close to 1 ha and those of wsl around 0.45 ha, while lri, wuls and unipd inventory 2.6 to 4.0 ha. Plots, plot identifiers and plot areas are taken unchanged from the harmonised EuFoRIa inventories, the same definition as in \citet{kaber2023}; no plot was re-cut or sub-sampled for this analysis. Plot area enters the analysis only through the per-hectare scaling of competition, where the basal area of the neighbours is the stand basal area of the plot minus the focal tree's own basal area, so that a large tree on a small plot does not count itself as competition. For a tree of 50 cm on the smallest plot, this subtraction is 0.98 m\textsuperscript{2} ha\textsuperscript{\ensuremath{-}}\textsuperscript{1}. The models carry no plot-size term and no random effect per plot; the random effects are per reserve.

\begin{figure}[H]
\centering
\includegraphics[width=\linewidth,height=0.72\textheight,keepaspectratio]{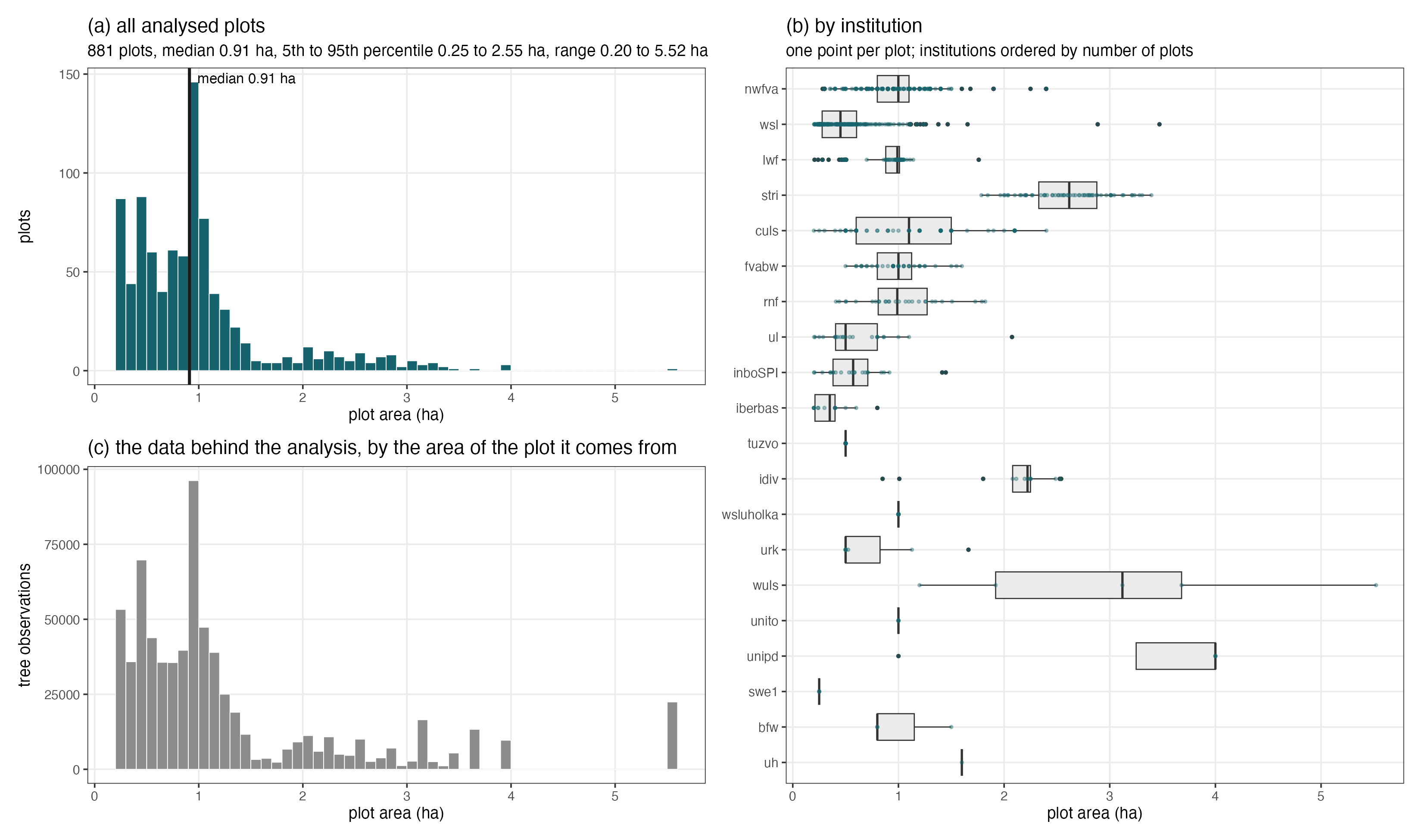}
\caption[]{The areas of the inventory plots. (a) All analysed plots; the solid line is the median. (b) By institution, one point per plot, institutions ordered by the number of plots. (c) The same areas weighted by the tree observations each plot contributes, so the panel shows how the tree observations are distributed over plot areas.}
\label{fig:S1}
\end{figure}

\subsection{Figure S2. The data per species}\label{figure-s2.-the-data-per-species}

\begin{figure}[H]
\centering
\includegraphics[width=\linewidth,height=0.71\textheight,keepaspectratio]{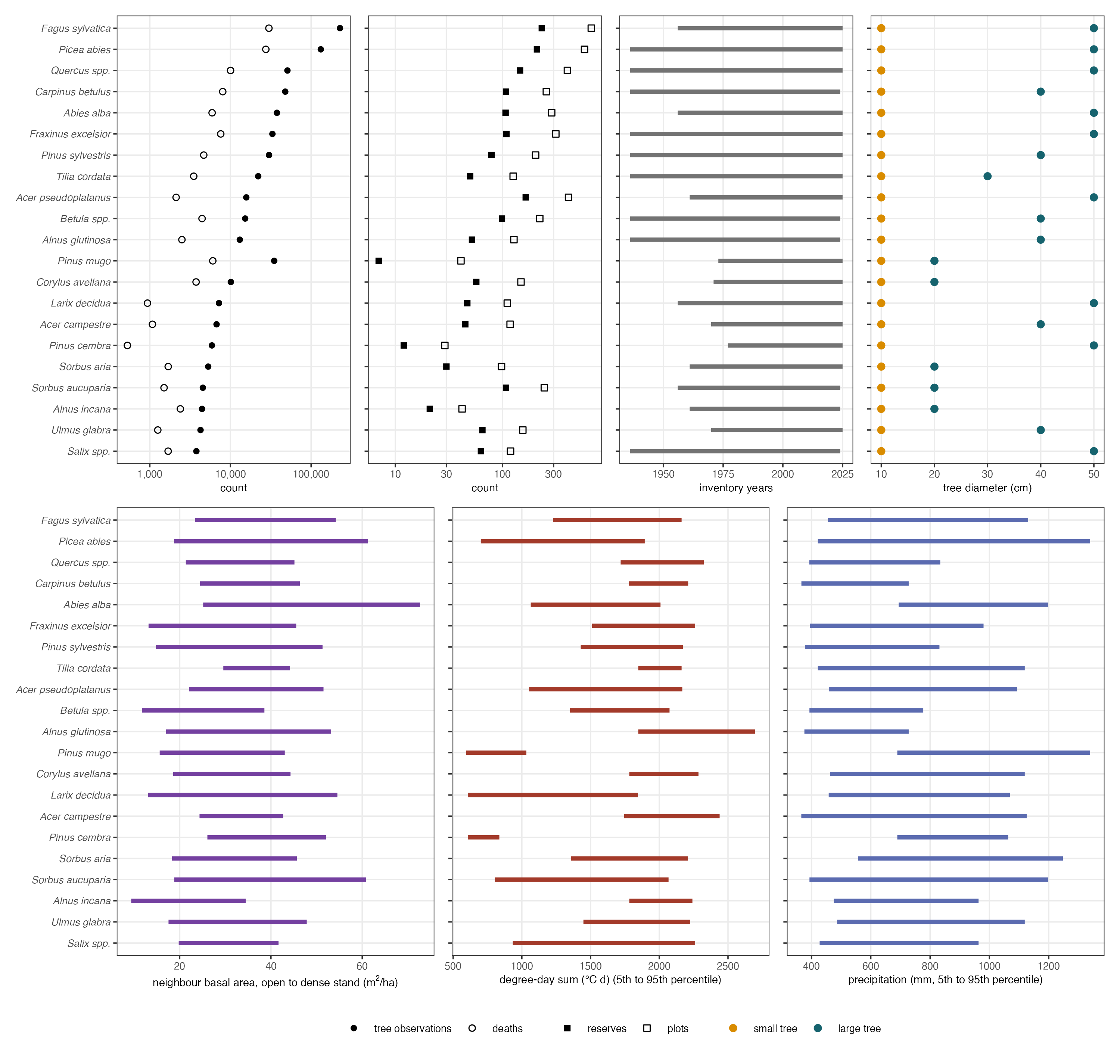}
\caption[]{The data per species, the 11 taxa in descending order of the number of observations: tree observations and deaths, reserves and plots, the years covered by the inventories, the two tree sizes (the small tree is the same for every species, the large tree the highest of four diameters below the species' 95th percentile; Methods), and the 5th to 95th percentiles over the species' tree observations of neighbour basal area (the open and the dense stand), degree-day sum and precipitation.}
\label{fig:S2}
\end{figure}

\subsection{Figure S3. The climate envelope for all species and the data behind its climatic positions}\label{figure-s3.-the-climate-envelope-for-all-species-and-the-data-behind-its-climatic-positions}

\begin{figure}[H]
\centering
\includegraphics[width=\linewidth,height=0.6\textheight,keepaspectratio]{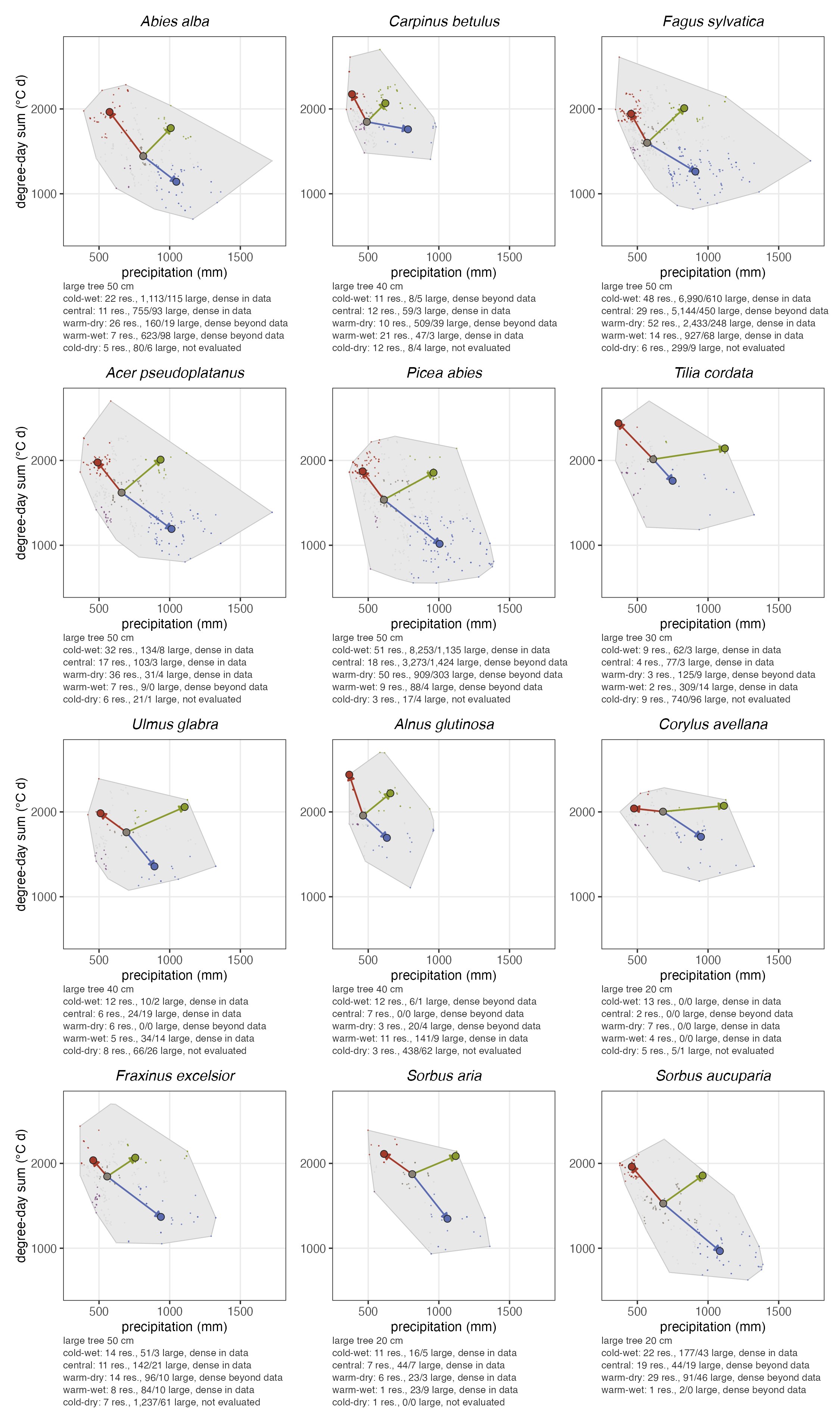}
\caption[]{The climate envelope of every analysed species, with its climatic positions, the gradients between them and the data behind each position (continued in the second part). All panels carry the same climate axes, so the envelopes can be compared between species: the grey polygon is the species' envelope (the convex hull of the plots where it occurs), the small dots are its plots coloured by climatic position, the circled dots are the median climate of each evaluated climatic position, where its effects are evaluated, and the arrows are the gradients that run from the central climate to the others. Under each panel: the species' large tree (Methods), and for every climatic position with plots the number of reserves, the tree observations and deaths of trees at or above the large-tree diameter, and whether the species' dense stand (its 95th percentile of neighbour basal area) lies within the 99th percentile of that position; where it lies beyond, the estimates of \hyperref[fig:4]{Figure~4} are drawn as open symbols. The cold and dry corner is not evaluated (Methods); its plots are in the models. Because the climatic positions are terciles within a species' own envelope, the same absolute climate belongs to different climatic positions in different species; the last panel of the second part is a schematic of that rule in tercile units. The slope of each cloud is the correlation of the two climate variables within the species, which the Methods quote.}
\label{fig:S3}
\end{figure}

\begin{figure}[H]
\centering
\includegraphics[width=\linewidth,height=0.8\textheight,keepaspectratio]{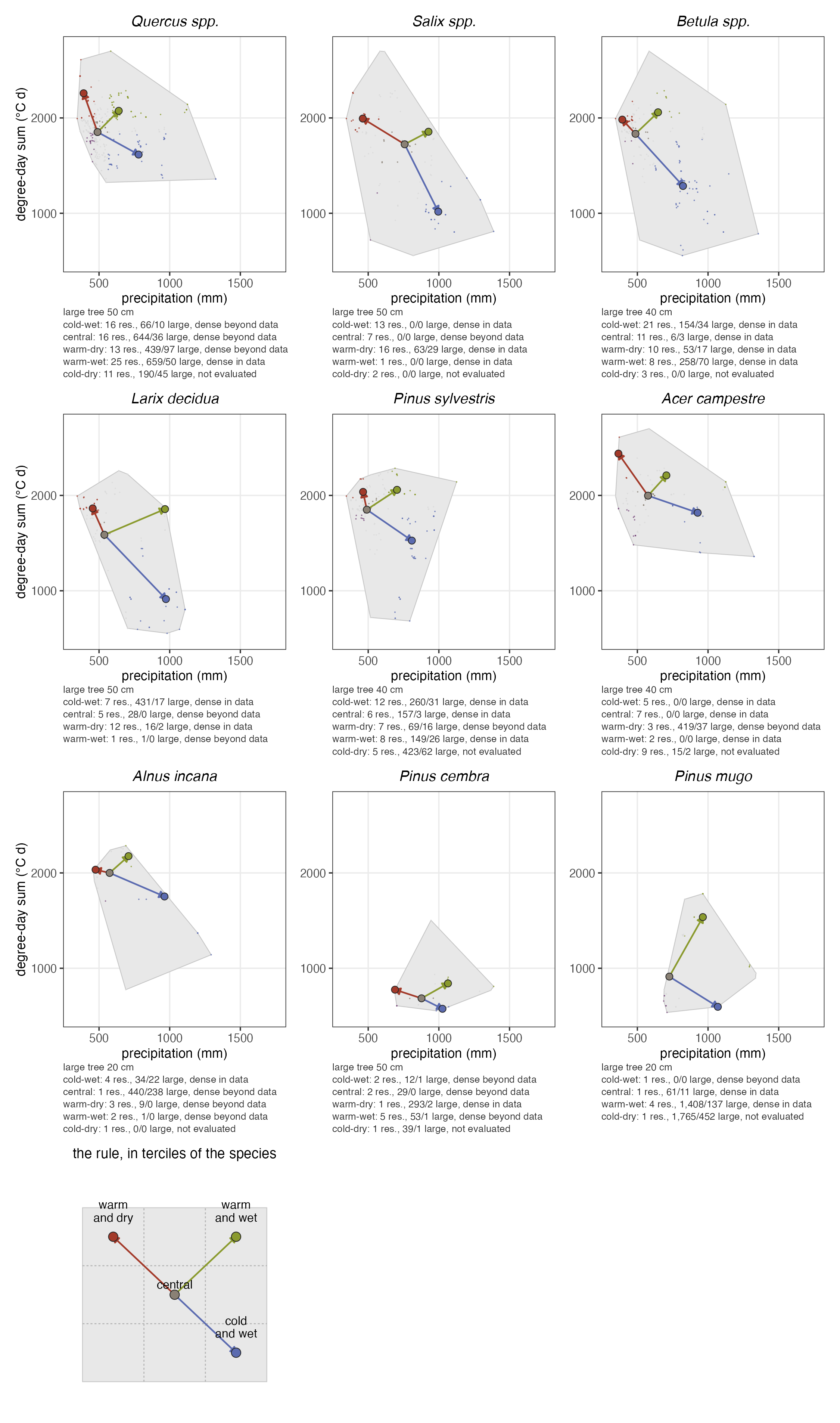}

\small \hyperref[fig:S3]{Figure S3}, continued.
\end{figure}

\subsection{Figure S4. The model of each species}\label{figure-s4.-the-model-of-each-species}

\begin{figure}[H]
\centering
\includegraphics[width=\linewidth,height=0.63\textheight,keepaspectratio]{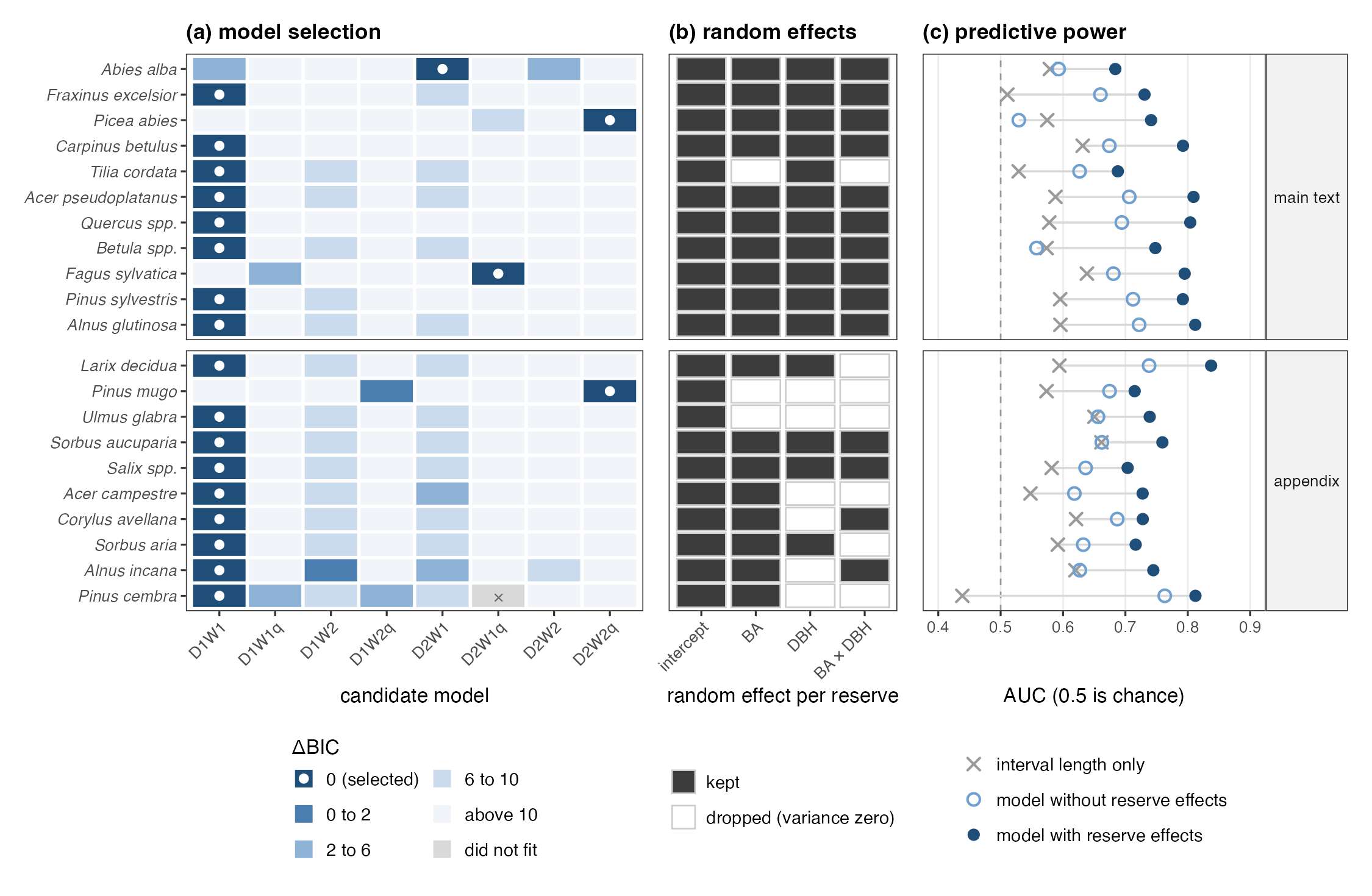}
\caption[]{The model of each species, the 11 taxa in descending order of the number of observations, in the order of Figures \hyperref[fig:5]{5} and \hyperref[fig:6]{6}. (a) Model selection: the BIC of each of the 8 candidate models relative to the selected model (white dot), the candidate model with the lowest BIC. Darker tiles mark candidates close to the selected model; a difference above 10 means a candidate is clearly worse (\citealp{raftery1995}). D and W are the polynomial degrees of the climate response in degree-day sum and in precipitation, and q marks the candidates with quadratic stand basal area \ensuremath{\times} climate and stand basal area \ensuremath{\times} size \ensuremath{\times} climate terms; one candidate model of \emph{Pinus cembra} did not converge. (b) Random effects per reserve: the intercept and the slopes kept for each species; a slope whose variance was estimated as zero was removed (Methods). BA, stand basal area; DBH, tree diameter. (c) Predictive power as the AUC for death within the inventory interval (0.5 is chance, 1 is perfect separation): ranking trees by the length of the inventory interval alone, the model without the reserve effects, and the model with them. The AUCs are in-sample.}
\label{fig:S4}
\end{figure}

\subsection{Figure S5. Annual mortality along the main climatic gradient}\label{figure-s5.-annual-mortality-along-the-main-climatic-gradient}

\begin{figure}[H]
\centering
\includegraphics[width=\linewidth,height=0.62\textheight,keepaspectratio]{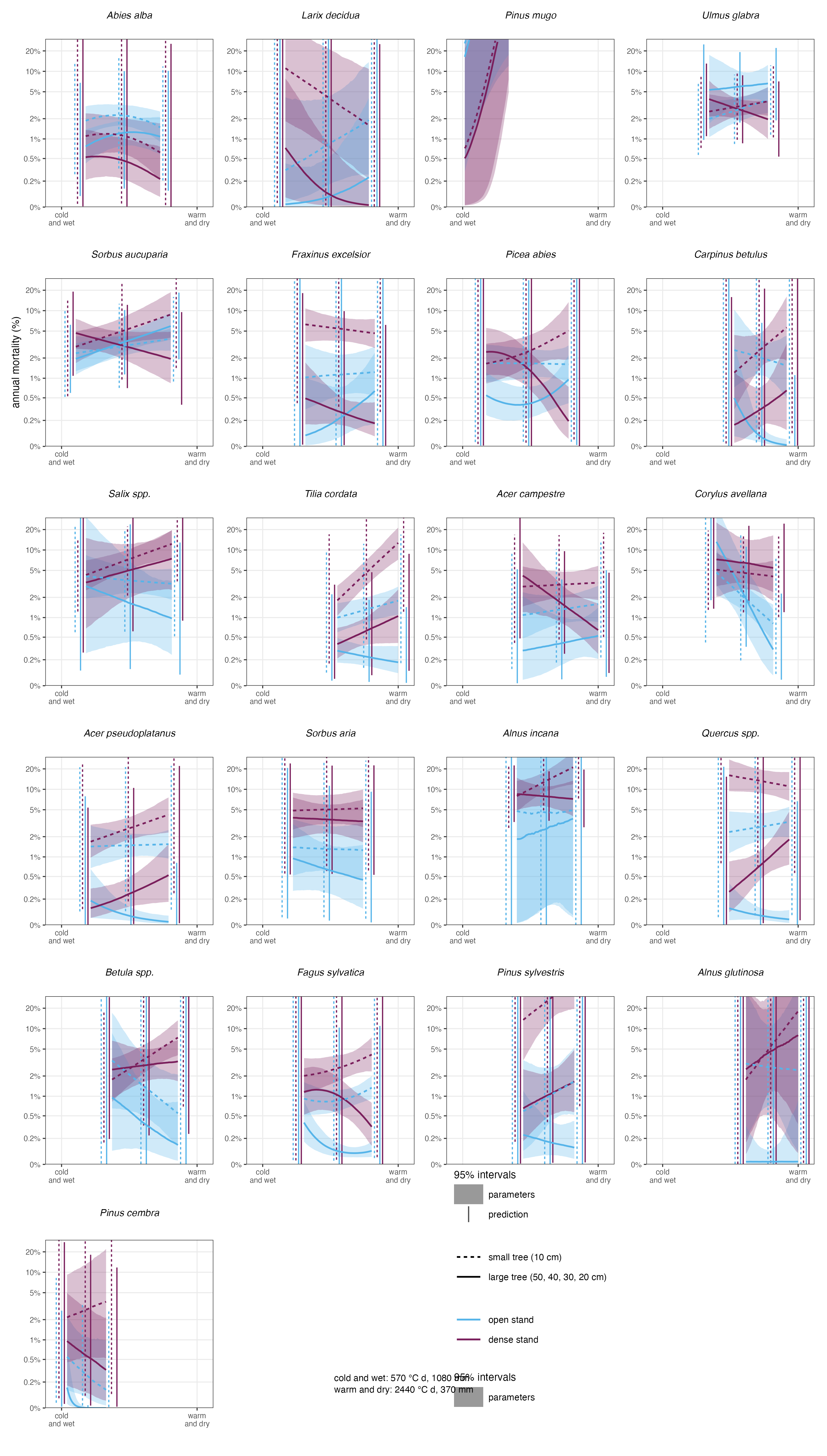}
\caption[]{Annual mortality of a small (dashed) and a large (solid) tree along the main climatic gradient of all analysed species, from the median climate of the cold and wet climatic position to that of the warm and dry one, in an open (light) and a dense stand (dark). The x axis has the same limits in every panel (values of its two ends beside the legend); each species' curves lie where its own gradient falls on it. Curves: the median over 2,000 draws of the fixed effects, for a reserve of median mortality. Transparent band: 95\% confidence interval. Whiskers, at the two ends and the centre of the gradient: 95\% prediction interval for a tree in a new, unobserved reserve, from drawing the intercept and the slopes of a new reserve with each draw of the fixed effects. The reserve intercept alone has a standard deviation of 0.20 to 1.48 on the log hazard scale in 20 of the 21 species, so one standard deviation multiplies the annual hazard by 1.2 to 4.4. The whiskers are left out for Pinus mugo, whose reserves differ so much (standard deviation of the reserve intercepts 4.5) that a prediction interval has no meaning. The y axis is the same for every species, from 0\% to 30\% a year, linear below 0.1\% and logarithmic above it; curves, bands and whiskers beyond 30\% are cut.}
\label{fig:S5}
\end{figure}

\subsection{Figure S6. The competition effect of all species}\label{figure-s6.-the-competition-effect-of-all-species}

\begin{figure}[H]
\centering
\includegraphics[width=\linewidth,height=0.74\textheight,keepaspectratio]{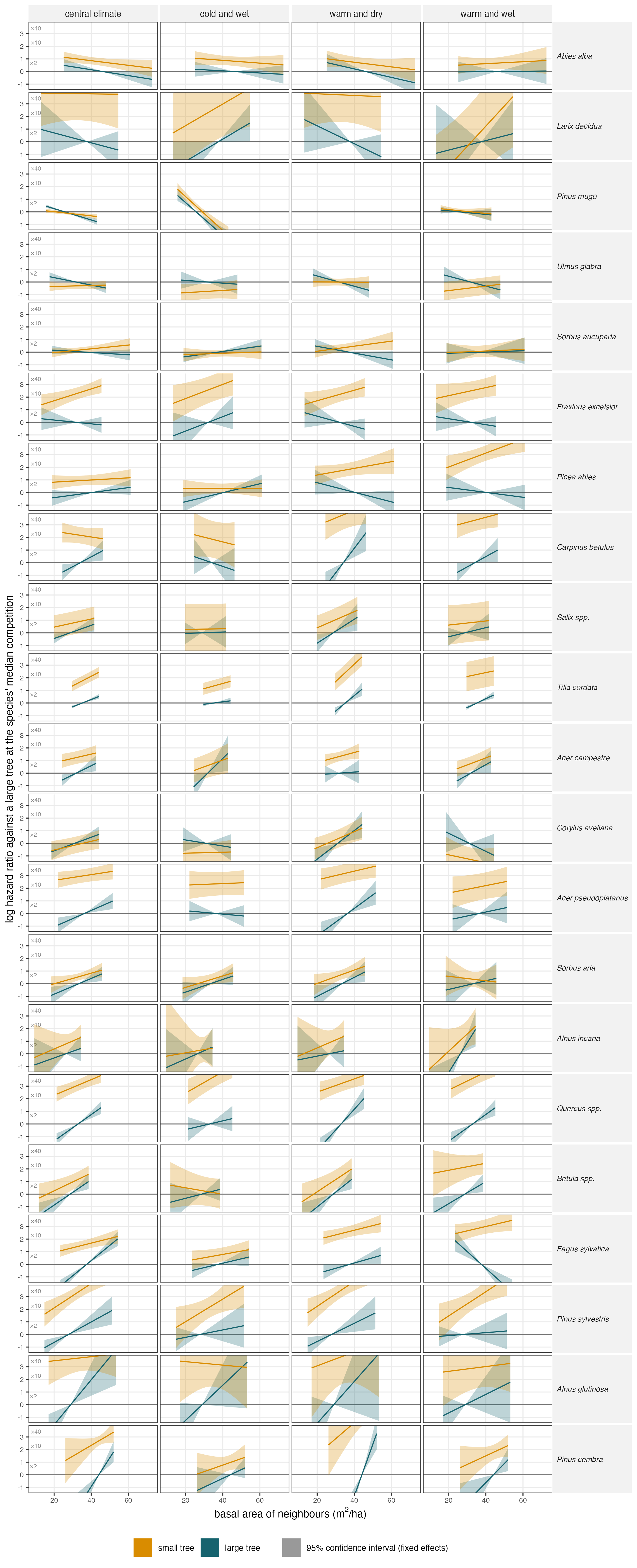}
\caption[]{The competition effect of all 21 analysed species, drawn as in \hyperref[fig:5]{Figure~5}. Several species have only one or two reserves in some climatic positions (\hyperref[fig:S3]{Figure S3}).}
\label{fig:S6}
\end{figure}

\subsection{Figure S7. The competition effects and the two advantages of large trees of every species}\label{figure-s7.-the-competition-effects-and-the-two-advantages-of-large-trees-of-every-species}

\begin{figure}[H]
\centering
\includegraphics[width=\linewidth,height=0.64\textheight,keepaspectratio]{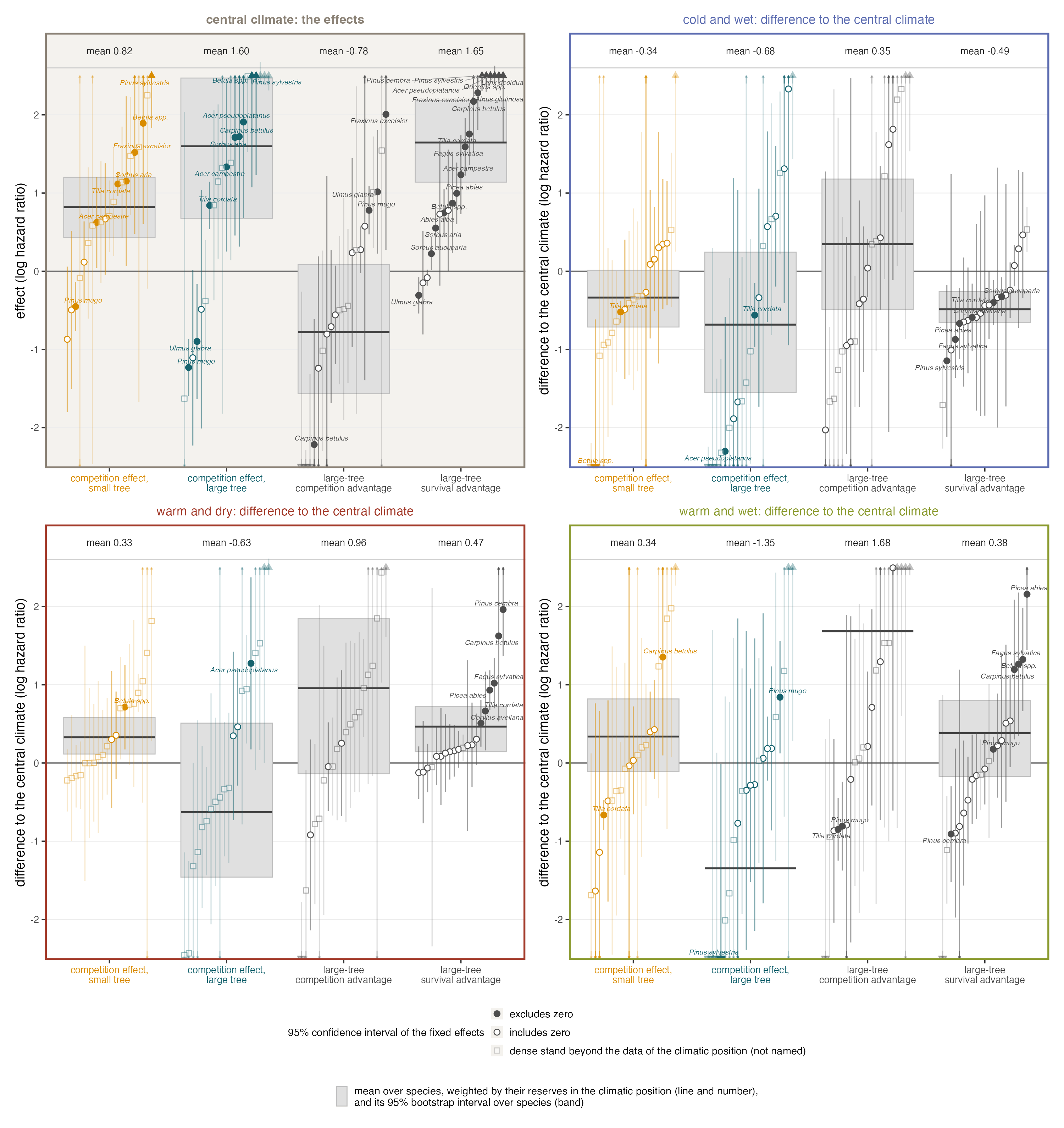}
\caption[]{The competition effects and the two advantages of large trees for all 21 species in the central climate (top left, tinted) and their difference to the central climate in the three other climatic positions (zero: no change); the species behind the violins of \hyperref[fig:4]{Figure 4}. Columns: the competition effect of the small (amber) and the large tree (teal) from an open to a dense stand; the large-tree competition advantage (small minus large tree); and the large-tree survival advantage at median competition. Both advantages are positive when the large tree has the lower mortality or the weaker competition effect. Points: species with their 95\% confidence interval, filled and named where it excludes zero. Pale open squares: the species' dense stand lies beyond the basal area observed in the climatic position; these estimates are not named but are counted in the mean. Line, band and number: the mean over species weighted by their reserves, with its 95\% bootstrap interval. Intervals beyond the axis end in an arrowhead; estimates beyond it are triangles at the edge.}
\label{fig:S7}
\end{figure}

\subsection{Figure S8. The large-tree survival advantage of all species}\label{figure-s8.-the-large-tree-survival-advantage-of-all-species}

\begin{figure}[H]
\centering
\includegraphics[width=\linewidth,height=0.74\textheight,keepaspectratio]{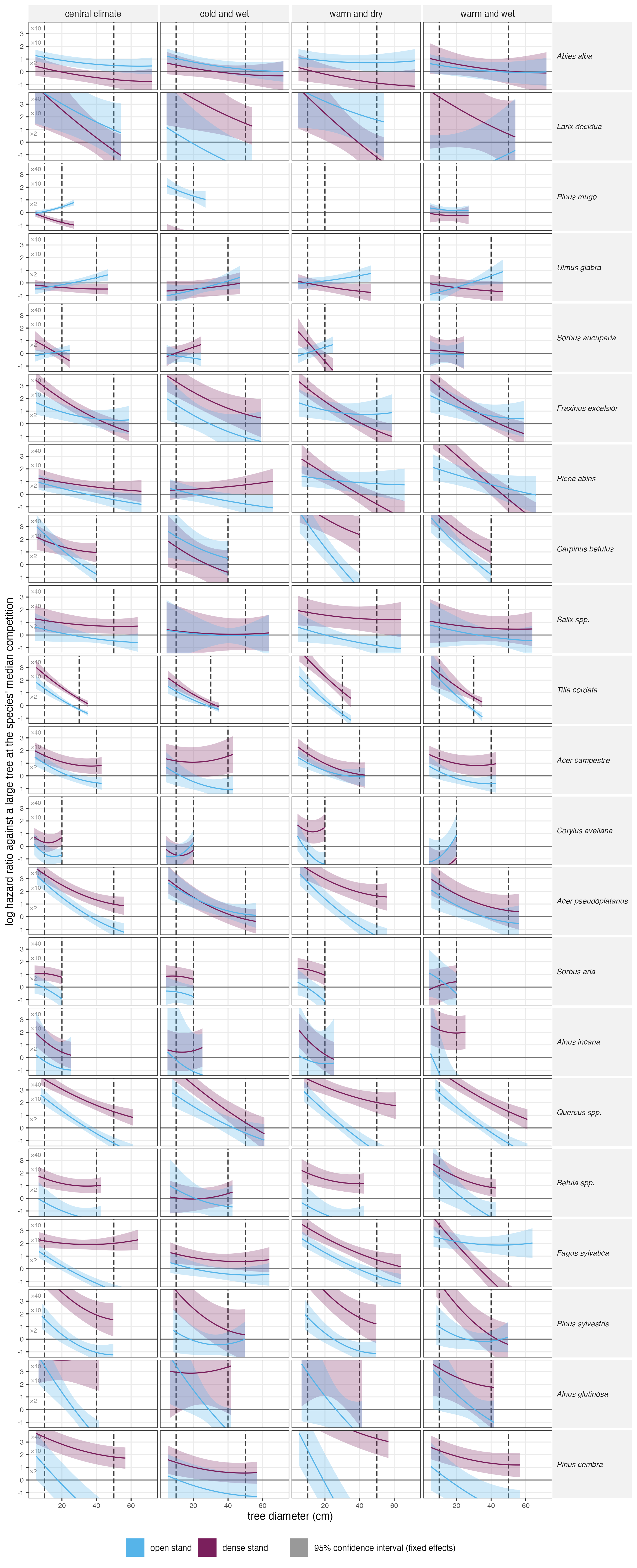}
\caption[]{The large-tree survival advantage of all analysed species, drawn as in \hyperref[fig:6]{Figure~6}. Corylus avellana and Sorbus aria have almost no trees of 20 cm, so their large tree lies outside their data.}
\label{fig:S8}
\end{figure}

\subsection{Figure S9. The summary of Figure 4 with the basal area of larger trees and with plot size}\label{figure-s9.-the-summary-of-figure-4-with-the-basal-area-of-larger-trees-and-with-plot-size}

\begin{figure}[H]
\centering
\includegraphics[width=\linewidth,height=0.67\textheight,keepaspectratio]{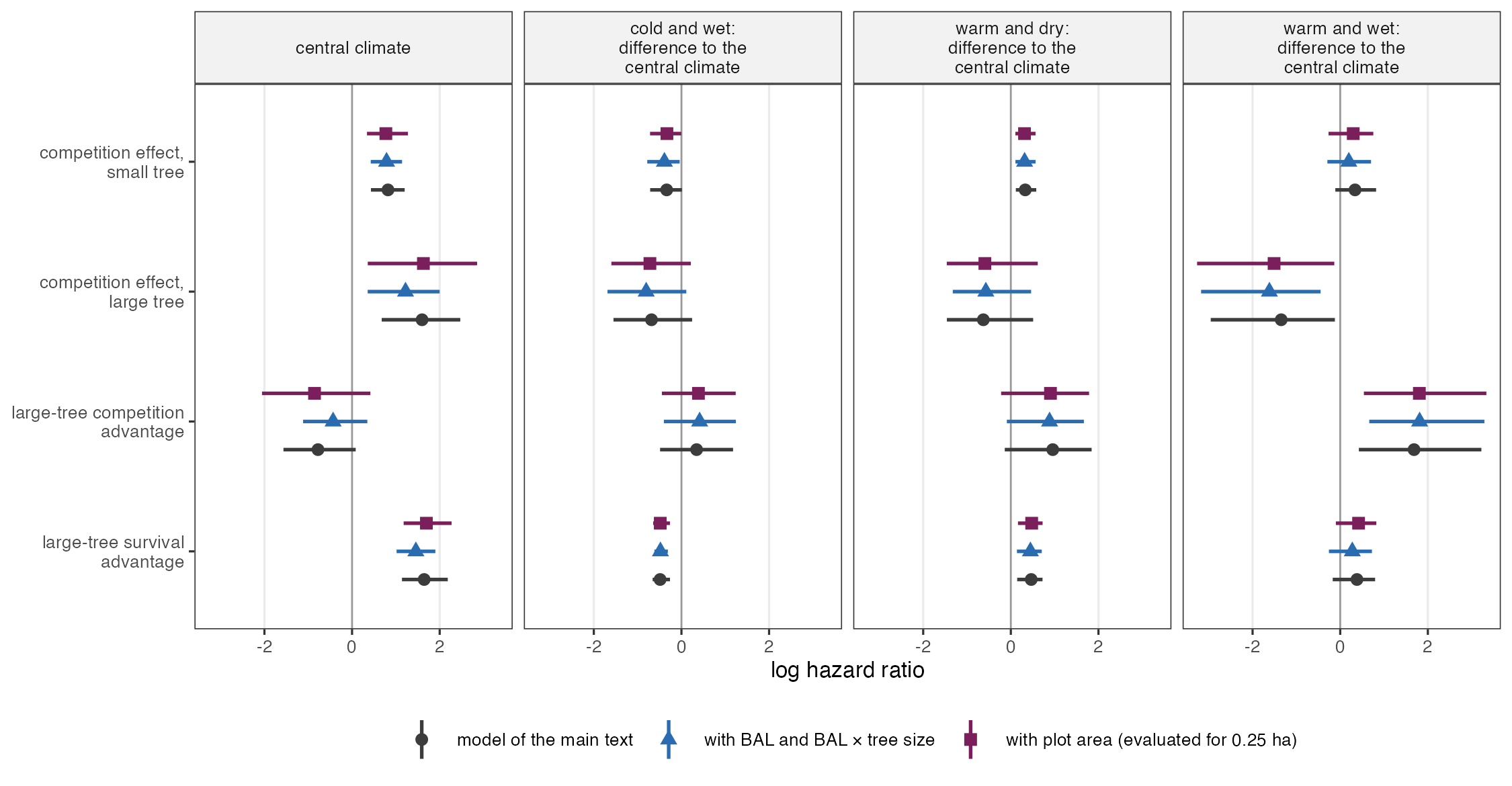}
\caption[]{The summary of \hyperref[fig:4]{Figure 4} with the basal area of larger trees (BAL) and with plot size. Points and lines: the mean over species weighted by their reserves, with its 95\% bootstrap interval, from the model of the main text (grey circles), from the same model with BAL and BAL \ensuremath{\times} tree size added (blue triangles), and from the same model with log plot area and its interactions with stand basal area and with stand basal area \ensuremath{\times} tree size added, evaluated for a plot of 0.25 ha (wine squares). BAL is taken along stand basal area for a tree of the given size, so the competition effect is that of a denser stand for a tree with its usual rank among its neighbours. First block: the central climate; the other blocks: the difference to it. With BAL and with plot size, every mean change from the central climate keeps its direction of effect.}
\label{fig:S9}
\end{figure}

\end{document}